\documentclass{aa}  
\usepackage{graphicx}
\usepackage{txfonts}
\usepackage{ae,aecompl}
\usepackage{graphicx}	
\usepackage{epstopdf}  
\usepackage{amsmath}	
\usepackage{amssymb}
\usepackage{booktabs}
\usepackage{multirow}
\usepackage{epstopdf}
\usepackage{siunitx}
\usepackage{subcaption}
\usepackage{lscape}
\usepackage{float}
\usepackage{longtable}
\usepackage{pdflscape}
\usepackage{booktabs}
\usepackage{placeins}
\usepackage[shortcuts]{extdash}   
\usepackage{threeparttable}
\usepackage[dvipsnames]{xcolor}
\usepackage{newtxtext,newtxmath}
\DeclareGraphicsExtensions{.png,.eps}
\def\ic        {IC 3418}
\def\hst        {{\em HST}\/}

\def\acs        {{\em ACS}\/}

\def\hii        {H II}

\usepackage[breaklinks=true,colorlinks=true,linkcolor=blue,citecolor=blue,urlcolor=blue]{hyperref}

\begin{document} 

\titlerunning{RPS tail of \ic}
   \title{A Virgo Environmental Survey Tracing Ionised Gas Emission (VESTIGE)}
   \subtitle{XXIII. The ram-pressure-stripped tail of the dwarf galaxy \ic{}: A multiwavelength analysis}

    \author{Navyasree Kovakkuni \inst{1} \and
           Médéric Boquien \inst{2} \and
           Alessandro Boselli \inst{3,4} \and
           Javier Alonso García \inst{1} \and
           Ming Sun\inst{5} \and
           Sunil Laudari\inst{5,6} \and
           Samuel Boissier\inst{3} \and
           Patrick Côté\inst{7} \and
           Jean-Charles Cuillandre\inst{8} \and
           Laura Ferrarese\inst{7} \and
           Matteo Fossati\inst{9,10} \and
           Stephen Gwyn\inst{7} 
           Gerhard Hensler\inst{11} \and
           Elena Sofia Mangola\inst{3} \and
           Silvia Martocchia\inst{3}
   }
    \institute{
            Centro de Astronomía (CITEVA), Universidad de Antofagasta, Avenida Angamos 601, Antofagasta, Chile\\\email{navyasree.kovakkuni@ua.cl}
            \and Université Côte d'Azur, Observatoire de la Côte d'Azur, CNRS, Laboratoire Lagrange, 06000, Nice, France
            \and Aix-Marseille Univ., CNRS, CNES, LAM, Marseille, France
            \and INAF - Obsservatorio Astronomico di Cagliari, Via della Scienza 5,
            09047 Selargius (CA), Italy
            \and Department of Physics \& Astronomy, University of Alabama in Huntsville, 301 Sparkman Dr NW, Huntsville, AL 35899, USA
            \and Bryn Athyn College, 2945 College Drive, Bryn Athyn, PA 19009, USA
            \and National Research Council of Canada, Herzberg Astronomy and Astrophysics, 5071 West Saanich Road, Victoria, BC V9E 2E7, Canada
            \and AIM, CEA, CNRS, Université Paris-Saclay, Université Paris Diderot, Sorbonne Paris Cité, Observatoire de Paris, PSL University, F-91191 Gif-sur-Yvette Cedex, France
            \and Dipartimento di Fisica G. Occhialini, Università degli Studi di Milano Bicocca, Piazza della Scienza 3, I-20126 Milano, Italy
            \and INAF-Osservatorio Astronomico di Brera, via Brera 28, I-20121 Milano, Italy
            \and Department of Astrophysics, University of Vienna, Türkenschanzstrasse 17, 1180 Vienna, Austria
    }

   \date{Received 22 July 2026 ; Accepted 30 November 2026}

  \abstract
   {The environment influences galaxy properties,  including star formation (SF), metallicity, and morphology, and thus plays a crucial role in galaxy evolution. Ram pressure stripping (RPS) is a key mechanism in dense environments, removing gas from galaxies and forming extended tails rich in multiphase gas. While RPS is known to quench SF in galaxy disks, the stripped material is observed to host in situ SF under particular conditions. }
   {This work aims to characterize the stellar population, masses, and ages of star-forming regions in the RPS tail of the Virgo cluster galaxy \ic{}, and to investigate how SF proceeds in this low-density environment.}
   {We analyzed HST ultraviolet-optical imaging and utilized the CIGALE spectro-photometric modeling code to study the stellar population in the RPS tail of \ic{}.}
   {The sources in the tail exhibit a broad distribution of ages, with a median age of $\sim$143 Myr and stellar masses predominantly in the range of $10^{3.5}$--$10^{4.5}$~M$_\odot$. The recovered age-mass distribution indicates a population dominated by low-mass star clusters. However, evolutionary fading and observational incompleteness limit our ability to constrain older stellar populations.}
   {Our results indicate that SF in the RPS material of \ic{} occurs predominantly through the formation of young, low-mass stellar systems, highlighting the ability of the RPS gas to sustain in situ SF outside the main body of the galaxy.}

\maketitle
\section{Introduction\label{sec:intro}}
The environment plays a crucial role in driving the evolution of galaxies \citep[e.g.,][]{Dressler1980, Boselli2006, Peng2010,BoselliGavazii2014}, influencing their intrinsic properties, such as star formation (SF) activity, metallicity, or morphology. It is now well understood that the evolution of galaxies in high-density environments differs from that of field objects \citep{Dressler1997}. Studies conducted in nearby clusters (z$\lesssim$0.05) suggest that ram pressure stripping (RPS) is one of the dominant perturbation processes responsible for this observed differential evolution of galaxies in these large scale structures \citep[e.g.,][]{Vollmer2001, Roediger2005, Boselli2006,  Gavazzi2013, Boselli2014b, Moretti2023}. Ram pressure is the pressure exerted by the hot and dense intracluster medium on galaxies moving at a high velocity within the gravitational potential of the cluster, which perturbs the gas content within galaxies \citep{Gunn1972,Boselli2022}.

One of the hallmarks of this process is the removal of cold gas from the interstellar medium (ISM) without significantly disturbing the stellar content of the galaxy \citep[although see][]{Smith2012}. During the peak phase of RPS, the stripped material appears as tails extending away from the galaxy. There is growing observational and theoretical evidence that RPS can trigger SF in gas removed from galaxies and displaced to the intracluster medium \citep[ICM; e.g.,][]{Sun2007,Yoshida2008,Kapferer2009, Hester2010,Tonnesen2012, Fumagalli2014, Kenney2014, Roediger2014, Fossati2016,Poggianti2017, Vulcani2018, Poggianti2019}. However, SF in stripped tails is not ubiquitous. Although some RPS systems exhibit prominent UV and H$\alpha$ bright star-forming regions, others have little or no evidence of in situ SF \citep{Boissier2012, Boselli2016}. The survival of cold gas in these tails is itself challenging, as the stripped ISM is exposed to the hot ICM and can be disrupted by processes such as thermal conduction and hydrodynamic mixing \citep{Tonnesen2012}. Understanding why SF is triggered in some stripped tails but suppressed in others remains an open question and provides a unique opportunity to test our understanding of SF under extreme conditions.

Many studies with the objective of understanding the effects of gas removal from galaxies focus on understanding the effect of RPS on galaxies with log(M/M$_\odot$) > 9.0 \citep[e.g.,][]{Abramson2011,Yagi2013, Boselli2014a,Boselli2018b,Cramer2019,Waldron2023,Werle2024}. For instance, the GAs Stripping Phenomena in galaxies with MUSE  \citep[GASP,][]{Poggianti2017} survey, one of the largest surveys of RPS galaxies, has observed a sample of 114 massive galaxies, but it lacks dwarf systems. Dwarfs are particularly interesting because the effects of ram pressure are expected to be especially intense in these systems, as their shallow gravitational potential wells result in a weaker gravitational restoring force against the removal of gas \citep[][and references therein]{Boselli2008a,Boselli2008b, BoselliGavazii2014}. Consequently, RPS can efficiently remove gas from these systems and strongly alter their SF activity. It is also one of the processes proposed to explain the prevalence of red ultra-diffuse galaxies in clusters \citep{Junais2021}. Understanding how SF proceeds in the stripped material and whether compact star-forming regions can form and survive within the tail is therefore essential for constraining the impact of the cluster environment on dwarf galaxies. Furthermore, the low metallicities, reduced dust content, and turbulent ISM conditions in dwarf irregular (dI) galaxies provide environments that may resemble, in some respects, the conditions under which SF occurred in the early Universe \citep{Kunth2000}. However, very few investigations have focused on dwarf galaxies and SF in their stripped tails \citep{Hester2010,Fumagalli2011,Arrigoni2012,Steyrleithner2020,Boselli2021,Hota2021}.

\begin{figure*}   
\centering
\includegraphics[width=0.95\textwidth]{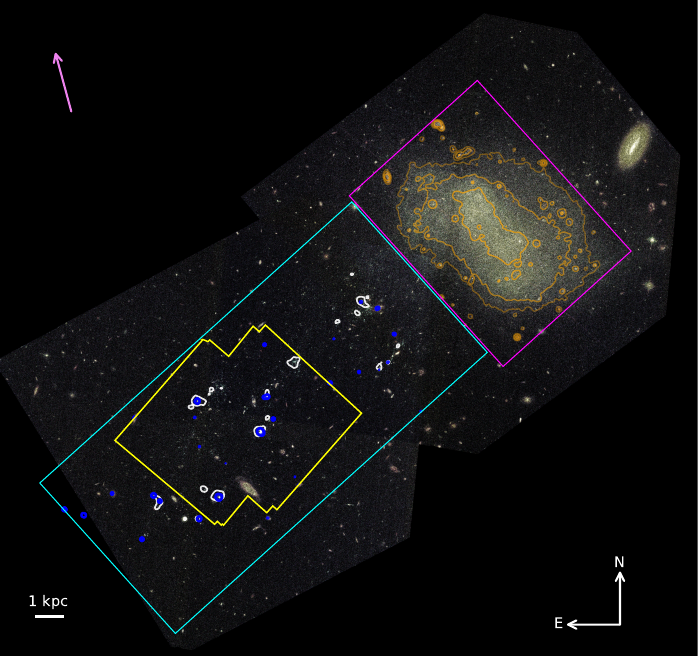}
\caption{\hst{} composite image of \ic{} (blue: F275W; green: F475W; red: F814W) along with vivid blue star-forming trails. The magenta box represents the main body of the galaxy, the cyan box shows the region considered as the tail of the galaxy, and the yellow polygon represents the footprint of the MUSE observations. The orange contours trace the stellar distribution of the main body using NGVS $i$ band image, while the white and blue contours trace the UV and H$\alpha$ emission in the tail observed with UVIT FUV and VESTIGE H$\alpha$, respectively. The violet arrow indicate the projected direction toward the center of the Virgo cluster.}
\label{fig:ic_composite}   
\end{figure*}

The Virgo cluster's large angular extent due to its close proximity \citep[16.5~Mpc,][where $1\arcsec=80$~pc]{Cantiello2024} presents a unique opportunity to study galaxy evolution and SF at a high resolution in the multiphased ICM. For this reason, the Virgo cluster is an ideal laboratory for studying galaxy evolution owing to its diverse environment (e.g., wide range in galaxy types, SF, luminosity, and metallicity.) and large angular extent. In this context, the Virgo Environmental Survey Tracing Ionised Gas Emission \citep[VESTIGE,][]{Boselli2018a} offers a panoramic and deep H$\alpha$ view of the cluster, allowing for the detection and characterization of ionized gas and star-forming regions in galaxies undergoing environmental interactions such as RPS. In this article, we present a detailed study of \ic{} (VCC 1217; Fig.~\ref{fig:ic_composite}), a low surface brightness dI galaxy \citep{Fumagalli2011} with a subsolar metallicity of $Z=0.012$~\citep[$\sim0.6\pm0.2\,Z_\odot$,][]{Kenney2014}. It is located in the blue sequence of the Virgo cluster \citep{Hester2010, Fumagalli2011, Jachym2013, Kenney2014, Hota2021}, and it is probably undergoing a transformation into a dwarf elliptical (dE) galaxy. Although classified morphologically as a transition object between the dE and a dI types, the galaxy exhibits a smooth and diffuse stellar distribution in its main body, characteristic of dEs, while simultaneously hosting a prominent tail of young star-forming regions extending to projected distances of $\sim17$~kpc from the disk. The proximity of \ic{} allowed us to probe star clusters on a small 100~pc scale, helping us to interpret how ram pressure affects the complex multiphase ISM. The galaxy is located 450~kpc away from the cluster's core, and its main physical properties are summarized in Table~\ref{tab:ic_property}. Several investigations have been carried out with the purpose of understanding the origin of the perturbation that has mostly affected \ic{} \citep[e.g.,][]{Hester2010, Fumagalli2011, Ohyama2013, Jachym2013, Kenney2014}. 

\begin{table}[!htbp]
    \centering
    \caption{Properties of \ic{}.}
    \label{tab:ic_property}
    \begin{tabular}{ccc}
     \hline \hline
    Parameter & Value & Reference\\
        \hline
        v$_{helio}$  &  176$\pm$15 (\text{km/s}) & (1)    \\
        Distance     &  16.5 (Mpc)               &  (2)  \\
        $M_{\star}$  & 3 ($10^{8} M_{\odot}$)  & (3)  \\
        SFR\tablefootmark{a} & $\sim$0 (M$_{\odot}$/yr)    &  \\
        Tail length  & 17 (kpc)                  & (4) \\
        Tail $M_{\star}$ (total) & 1.5 ($10^{6} M_{\odot}$) & \\
        Tail SFR (total) & 1.05 ($10^{-4}$ M$_\odot$/yr) & \\
        \hline
    \end{tabular}
    \tablefoot{ The tail stellar mass and SFR are derived in this work by summing over the individual star-forming regions.
    \tablefoottext{a}{Derived from VESTIGE data.}}
    \tablebib{(1) \citet{Kenney2014};
    (2) \citet{Mei2007};
    (3) \citet{Fumagalli2011};
    (4) \citet{Hester2010}.}
\end{table}

Studies combining ground optical and Galaxy Evolution Explorer (GALEX)-UV data revealed that \ic{} just interacted with the Virgo cluster and underwent a sudden truncation of its gas content due to RPS about 200~Myr ago \citep{Fumagalli2011}. A marginal CO detection in the main body suggests a molecular gas mass of $\sim$1.2$\times10^{6}$~M$_{\odot}$ \citep{Jachym2013}. \cite{Kenney2014} estimated the SF quenching time $\sim 300\pm100$~Myr, assuming a constant SF history. Using combined \hst{} UV/optical and the Ultraviolet Imaging Telescope (UVIT) imaging, \citet{Hota2021} resolved the star-forming clumps into several point sources and found that their average star formation rates (SFR) are $\sim4-7.4\times10^{-4}$~M$_{\odot}$~yr$^{-1}$, with the SFR increasing with distance from the main body. In this work, we use the unique set of multiwavelength data, combining new deep Hubble Space Telescope (HST) UV-optical imaging (F275W, F475W, F814W) and Multi Unit Spectroscopic Explorer \citep[MUSE]{Bacon2010} integral-field spectroscopy, with Next Generation Virgo cluster Survey (NGVS) broadband data ($u, g, r, i, z$), VESTIGE H$\alpha$ narrow-band observations and UVIT far-ultraviolet imaging (BaF2, CaF2-1). This dataset allows us to identify and study the properties of star-forming regions outside the main stellar body (the tail region shown with a cyan box in Fig.~\ref{fig:ic_composite}). The high angular resolution of \hst{} ($\sim$0.04--\ang{;;0.05} ) allows us to resolve compact star-forming regions and study their properties, while the \textit{MUSE} data provide complementary information on the ionized gas component. This multiwavelength dataset enables us to directly probe how the SF proceeds in the gas removed from the main body under extreme conditions.

The paper is structured as follows. In Sect.~\ref{sec:data} we present the multiwavelength data used in this work. In Sect.~\ref{sec:method} we  describe the methodology and present the results. In Sect.~\ref{sec:sed} we present the SED modeling and derived physical properties of the star-forming regions in the stripped tail of the galaxy and in Sect.~\ref{sec:discussion} we discuss the results. The conclusion follows in Sect.~\ref{sec:conclusion}. 

\section{Multiwavelength data}\label{sec:data}
We used the multiwavelength data available for \ic{}, covering a broad range of wavelengths ranging from the UV to the near infrared. 
Table \ref{tab:data} summarizes the data used in this work.
\begin{table}[!htbp]
\centering 
    \caption{Summary of the multiwavelength data used in this study}
    \begin{tabular}{l l l l}
    \hline \hline
         Telescope & Instrument & Filter & Resolution\\
    \hline
       
       \multirow{3}{*}{HST} & WFC3/UVIS & F275W & $\sim$ \ang{;;0.04} \\
       & \multirow{2}{*}{ACS/WFC} & F475W &  \multirow{2}{*}{$\sim$ \ang{;;0.05}}  \\
         &  & F814W &  \\
        \hline
         \multirow{2}{*}{ASTROSAT\tablefootmark{a}} & \multirow{2}{*}{UVIT} & BaF2 &\multirow{2}{*}{\ang{;;1.2}}   \\
          &  & CaF2-1 &  \\
    \hline
    
      \multirow{5}{*}{CFHT\tablefootmark{b}} & \multirow{5}{*}{Megacam} & \textit{u} & \multirow{5}{*}{\ang{;;0.6}} \\
        &  & \textit{g} &  \\
          &      & \textit{i} &  \\
         &      & \textit{z} & \\
    \hline
        
           \multirow{2}{*}{CFHT}\tablefootmark{c} & \multirow{2}{*}{Megacam} & MP9603 & \ang{;;0.56}  \\
            &  & \textit{r} & \ang{;;0.6}   \\
    \hline
         VLT & MUSE & - & $\sim$~\ang{;;0.9} \\
    \hline
    \end{tabular}  
    \tablefoottext{a}{Data obtained from the study of \citet{Hota2021}\\}
    \tablefoottext{b}{Data obtained from NGVS survey \citep{Ferrarese2012}\\}
    \tablefoottext{c}{Data obtained from VESTIGE survey \citep{Boselli2018a}}
    \label{tab:data}
\end{table}

\subsection{Hubble Space Telescope}
\ic{} was observed as part of the \hst{} program 12756 (PI: M. Sun), with the Advanced Camera for Surveys (ACS) in the F475W and F814W filters, as well as with the Ultraviolet-Visible (UVIS) channel of the Wide Field Camera 3 (WFC3) in the F275W filter. The observations were carried out on 2 March 2013 with total exposure times of 5292~s, 2912~s, and 1356~s for the F275W, F475W, and F814W filters, respectively, obtained from six, four, and four individual exposures.  Due to its proximity, the $\sim$0.04--\ang{;;0.05} angular resolution of \hst{}, corresponding to $\sim3$~pc at the distance of the cluster, allows us to resolve and study the properties of individual star clusters. The observations reach median $5\sigma$ limiting magnitudes of 26.80, 27.77, and 27.06~mag in the F275W, F475W, and F814W filters, respectively. We note here that all magnitudes are reported in the AB magnitude system. The optical bands enable the detection of faint features (e.g., faint compact sources in the RPS tail), while the F275W data allow for the detection of young stellar populations and add important information on the starburst in the last $\sim10^{8}$~yr. 
To ensure maximum accuracy, we use images corrected for charge transfer efficiency.

The images are cosmic-ray (CR) cleaned and processed by the standard \hst{} pipeline. The images in the F275W, F475W, and F814W filters were aligned with the world coordinate system~(WCS) using TweakReg~\citep{Gonzaga2012} followed by the {\em Guide Star Catalog II~(GSC2)}~\citep{Lasker2008} to perform absolute astrometry. Then, a F475W mosaic is created by integrating all frames using AstroDrizzle~\citep{Gonzaga2012}. Mosaics of F814W and F275W are also created with exact process keeping dimension of F475W. The pixel scale was set to 0.03\arcsec (2.4~pc). We employ deepCR \citep{Zhang2019} for removing cosmic rays in the {\em ACS} data. The method automatically generates a masked implant that captures CRs and subsequently sifts them out. For the {\em UVIS} filter, we rely on AstroScrappy~\citep{Dokkum2001}. It assumes that a real source such as a star or a galaxy has a smooth gradient light profile, whereas spurious sources such as CRs exhibit discontinuities in their  light profile gradients. Lastly, we run SExtractor~\citep{Bertin1996} and cross-correlate individual sources in all filters. Sources detected in only one band are considered potential CRs. We verify all these candidates as CRs and subsequently remove them from the images.

Photometric uncertainties were estimated by combining the Poisson noise from the source counts, the local background noise measured around each source, and the detector read noise. These uncertainties were propagated to the measured fluxes and magnitudes and used in the subsequent analysis.

\subsection{VLT MUSE}

\ic{} was observed with \textit{MUSE} during the science verification programme 60.A-9349(A) on 2014 June 21 in Wide Field Mode. The observations were obtained under photometric conditions with a median seeing of $\sim$ 0.9$''$ and an  airmass of 1.23-1.34. The wavelength coverage is 4750 - 9350 \AA\ with a spectral resolution of $R$ $\sim$ 2500 at the wavelength of H$\alpha$ emission line. There are two overlapping fields (see Fig.~\ref{fig:ic_composite}), each with three 865~s observations.

The raw data were reduced using the standard \textit{MUSE} pipeline \citep{Weilbacher2020}. The observations did not include separate sky exposures; therefore, additional sky subtraction was performed using Zurich Atmosphere Purge software (ZAP; \citealt{Soto2016}). The individual datacubes were then combined into a final mosaic using the CubeMosaic class implemented in the \textit{MUSE} Python Data Analysis Framework (MPDAF) package \citep{Bacon2016} (see \citealt{Luo23} for more details).

To enhance the diffuse emission in the tail, the final datacube was smoothed with a Gaussian kernel of 4 spaxels (or 0.8$''$). Emission lines were fitted with Gaussian profiles using Kubeviz \citep{Fossati2016} to derive the emission line fluxes and the kinematics of the ionized gas. The strong emission lines, such as  H$\alpha$, [N II], [SII], H$\beta$, [OIII], and [OI] were fitted simultaneously with a common velocity and velocity dispersion, following the default Kubeviz procedure. The fit is primarily constrained by H$\alpha$, which is the strongest emission line in these data. The stellar continuum in the \hii{} regions analyzed in this work is weak given their young ages ($<10$~Myr). We used penalized pixel-fitting (pPXF) method \citep{Cappellari2004,Cappellari2017} to assess the contribution of underlying stellar Balmer absorption and found it to be consistent with zero, with no significant effect on the measured emission-line fluxes within the quoted uncertainties. Spaxels with  signal-to-noise ratio (S/N) $<3$, velocity or velocity dispersion uncertainties $>$ 50 km s$^{-1}$, or extreme outlier values (identified within the Kubeviz fitting code) were masked.

\subsection{UVIT}
The Indian multiwavelength astronomy satellite \citep[AstroSat,][]{Agrawal2006}, consists of five instruments, four of which observe in the soft and hard X-ray wavelengths and the Ultra-Violet Imaging Telescope \citep[UVIT,][]{Kumar2012} in ultraviolet (UV). The galaxy \ic{} was observed using two FUV filters of UVIT, F148W (BaF2) and F154W (CaF2-1), in May 2018 \citep{Hota2021}. The data calibration was carried out following the instructions provided in \citep{Tandon2020}.

\subsection{CFHT Megacam}
The NGVS survey is an optical imaging survey carried out using the 1~deg$^2$ MegaCam instrument on the Canada French Hawaii Telescope (CFHT). The survey performed deep imaging of the Virgo cluster in four band-passes (\textit{u$^\ast$, g$^\prime$, i$^\prime$, z$^\prime$}) spanning a total area of 104~deg$^2$ confined within the virial radius of the cluster \citep{Ferrarese2012}.

The Virgo Environmental Survey Tracing Ionized Gas Emission (VESTIGE), is a deep narrow-band H$\alpha$ survey of the Virgo cluster carried out using the MegaCam at CFHT \citep{Boselli2018a}. It covers the same area as the NGVS survey. Apart from the observations in the narrow-band H$\alpha$ filter ($\lambda_c = 6591$~\AA), the survey also carried out observations in the \textit{r}-band filter to subtract the stellar continuum. Data reduction was carried out following \citet{Boselli2018a}.

\section{Methodology}\label{sec:method}
Our study employs two complementary approaches to analyze the SF in the RPS galaxy \ic{}. First, we make use of the highest-resolution data (HST) available for this system to resolve and characterize individual star-forming regions. In the second part, we utilize the complete multiwavelength data available to perform SED modeling, which helps to derive the cluster ages and masses more precisely. Both of these methods are necessary because photometry alone does not allow us to fully comprehend the properties of the star clusters, while SED modeling depends on having well-defined cluster candidates and reliable photometry. Thus, by combining these techniques, we ensure a more robust analysis of the clusters. The following sections describe each of the methodologies in detail.

\subsection{Source identification and photometric analysis with HST}\label{sec:hst_srcs}
We divide the galaxy and its immediate environment into two regions: the main body of the galaxy and its RPS tail, as shown in Fig.~\ref{fig:ic_composite}. The galaxy region encloses the stellar disk and most of the compact sources associated with it. The tail region is defined on the basis of the morphology observed in the {\em CFHT} images and previous estimates of the tail length of the galaxy \citep{Hester2010, Fumagalli2011}. The sources were identified using SExtractor and aperture photometry was performed for the sources using a fixed circular aperture with radius of \ang{;;0.15}, corresponding to approximately three times the HST point-spread function (PSF) FWHM, in order to capture most of the flux from compact sources.

The initial photometric catalog contained 1495 sources. Since the aim of this work is to investigate young star-forming regions, we applied a series of quality control criteria to isolate young stellar populations and remove contaminants.
\begin{enumerate}
    \item We excluded sources brighter than 22.0 mag in both \acs{} filters (which provide the deepest and highest signal-to-noise detections for source classification) to remove bright foreground stars and imposed a faint-end limit of 28.5 mag to ensure reliable photometric detections.
    \item We retained sources with F475W $-$ F814W < 1.2~mag and F275W $-$ F475W < 3.0~mag to exclude red sources likely associated with faint red stars or background galaxies, thereby isolating the young blue star-forming regions in the stripped tail.
    \item We also excluded sources with S/N less than 3.0 in any band. 
\end{enumerate}
After applying these selection criteria, the final sample consists of 474 sources: 109 in the main body of the galaxy and 365 in the tail. 

\subsection{Comparison of color-color diagrams with SSP tracks}
\begin{figure}
    \centering
    \includegraphics[width=0.5\textwidth]{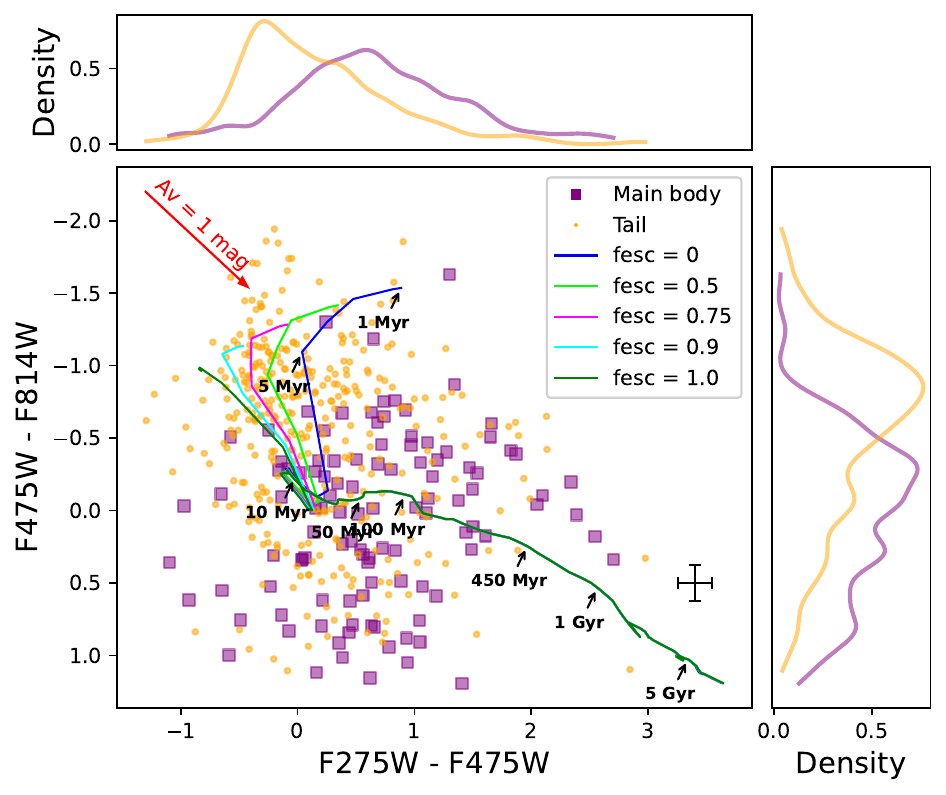}
    \caption{Color-color diagram for the sources identified in the main body (represented with purple square symbols) and tail (shown with orange dots) of the galaxy \ic{}, along with evolutionary tracks for $Z=0.008$. The black error bar represents the median error for the whole sample. The median F275W$-$F475W errors are 0.18~mag and 0.13~mag for main body and tail respectively. The median F475W$-$F814W errors are 0.09~mag and 0.13~mag for the main body and the tail, respectively. The red arrow indicates the direction of the reddening vector. The line plots at the top and right of the figure are the Gaussian kernel density estimates (KDEs) used to highlight the difference between the tail (orange line) and the main body (purple line) stellar populations. }
    \label{fig:ccd}
\end{figure}

In Fig.~\ref{fig:ccd}, we present the color-color diagram (CCD) for the sources located in the main body (represented as purple squares) and the RPS tail (represented as orange dots) of \ic{} generated using high-resolution HST imaging data (F275W, F475W, and F814W).
The observed CCD is examined using model tracks generated using CIGALE and derived by assuming a \cite{bc2003} single stellar population, a Salpeter IMF, a range of stellar population ages (1~Myr-10~Gyr) and fixed metallicity Z = 0.008, motivated by the subsolar metallicity measured from MUSE spectroscopy. 

Metallicity constraints for the tail region are taken from both the literature and new measurements. \cite{Kenney2014} reported that \ic{} tail metallicities range from $Z=0.36$~Z$_\odot$ to $Z=0.53$~Z$_\odot$, which corresponds to an absolute metallicities of approximately $Z \approx 0.0072 - 0.0106$ when adopting $Z_\odot = 0.02$, consistent with the solar metallicity adopted in the \citet{bc2003} models. Using the available MUSE data for a subset of the tail (see Fig.~\ref{fig:ic_composite}) we derived the metallicity for the star-forming regions using the N2 index \citep{Storchi1994}, adopting the calibration of \citet{Marino2013}. For the 7 resolved regions, the metallicity spans $Z = 0.005 -0.008$, with a median value of 0.0065. As a consistency check, we also estimated the gas-phase metallicity using the O3S2  diagnostic \citep{Kumari2019}. The resulting metallicities span approximately $Z = 0.007-0.014$, overlapping with the metallicity range inferred from the N2 diagnostic. Our estimates are also broadly consistent with the measurement by \citet{Kenney2014}, despite the different calibrations and small sample size. We adopted a metallicity value of 0.008 for our stellar population models, which lie within the observed range and are among the available discrete values for the \cite{bc2003} models. It thus provides a representative metallicity consistent with the observational constraints.

The tracks were produced by assuming an instantaneous burst, equivalent to a single stellar population. We also include nebular emission lines to the model tracks with different escape fractions ($f_{esc}$, the fraction of ionizing photons that escape the region without contributing to nebular emission) of ionizing photons, to take into account the younger stellar populations. For the young stellar populations considered here, extending to ages of a few hundred Myr, variations in the detailed form of star formation history (SFH) have a limited impact on the predicted colors \citep{Yoshida2008, Fumagalli2011}. For younger populations within this age range, the location of sources in the CCD is therefore more sensitive to nebular emission and $f_{esc}$ than to the assumed SFH.

\begin{figure}[!htbp]
    \centering
    \begin{minipage}{0.45\textwidth}
        \centering
        \includegraphics[width=\linewidth]{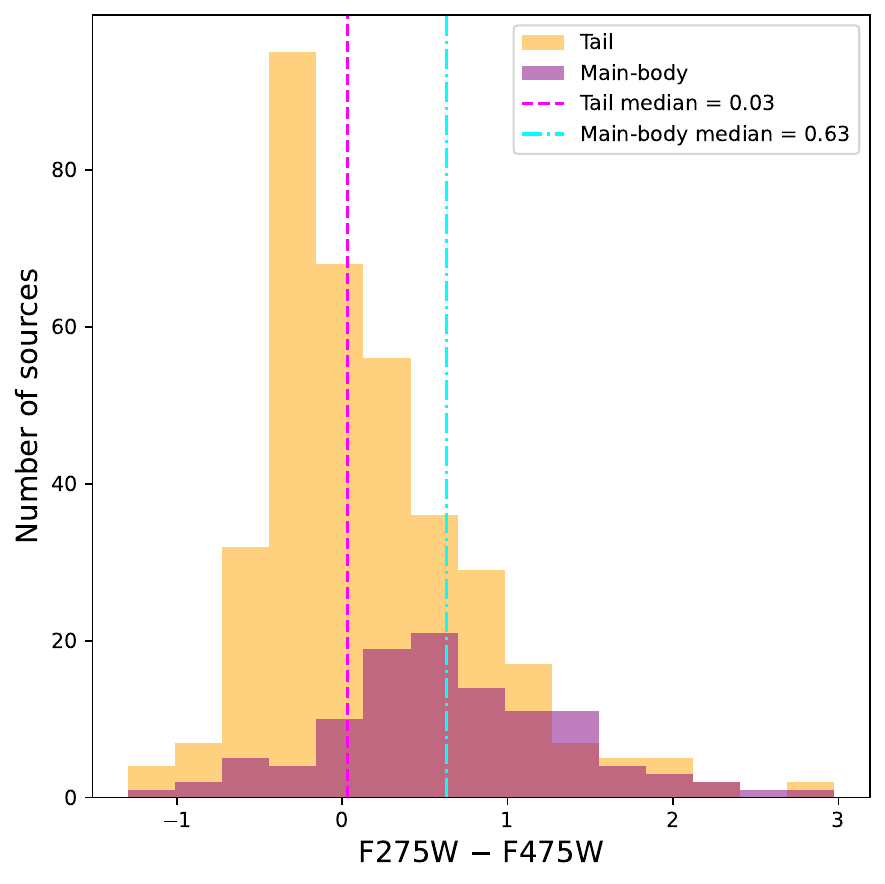}
    \end{minipage}
    \hfill
    \begin{minipage}{0.45\textwidth}
        \centering
        \includegraphics[width=\linewidth]{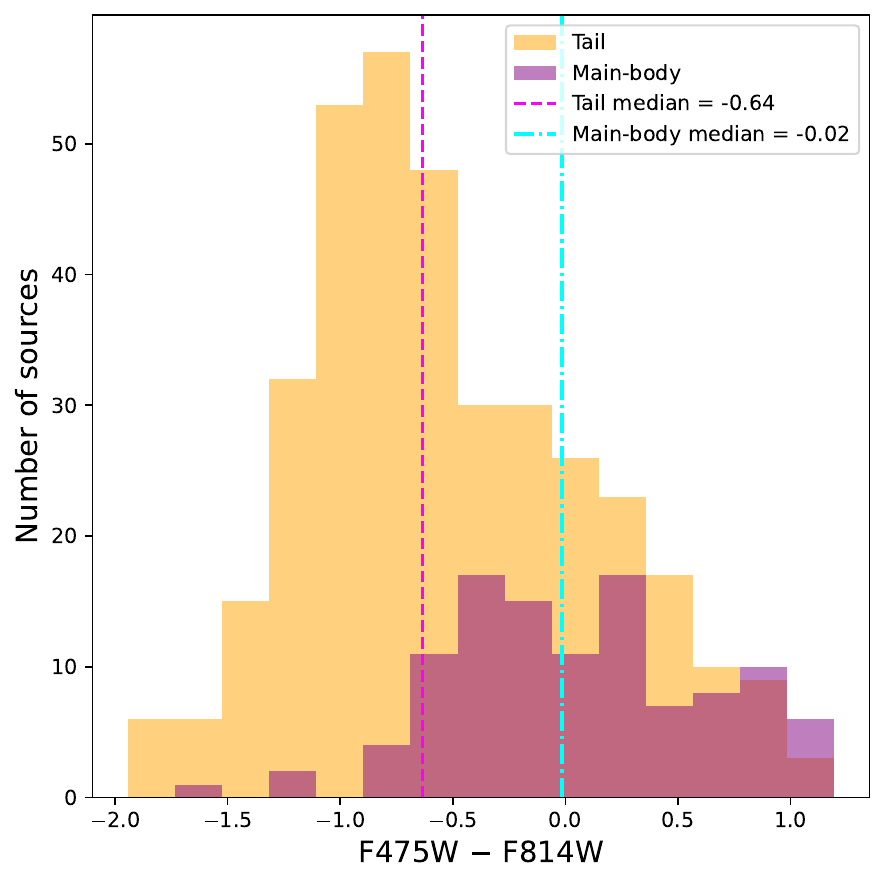}
    \end{minipage}
    \caption{Distribution of HST UV-optical and optical colors for compact star-forming regions in \ic{}. Top panel: histogram of F275W$-$F475W colors. Bottom panel: histogram of F475W$-$F814W colors. Star-forming regions identified in the RPS tail are shown in orange and those associated with the main body is shown in purple. The dashed lines shows the median color values of tail (magenta) and main body (cyan).}
    \label{fig:hist_color}
\end{figure}

The sources show median colors of F275W$-$F475W = 0.17 mag and F475W$-$F814W = $-$0.46 mag, with central 68$\%$ of the distributions spanning $-$0.37 to 0.96 mag and $-$1.03 to 0.33 mag respectively. Sources located in the RPS tail are predominantly bluer with median F275W$-$F475W and F475W$-$F814W colors of 0.03 and -0.64 mag, respectively, compared to 0.63 and -0.02 mag for the main-body sources. This difference is consistent with recent in situ SF likely triggered by RPS \citep{Boselli2022}, while the redder sources associated with the main body of the galaxy reflect older, evolved, stellar populations and/or higher dust attenuation. These trends are also reflected in the color distributions shown in Fig.~\ref{fig:hist_color}. 
The observed CCD can be broadly explained by the stellar evolutionary tracks  with different $f_{esc}$ values. For the redder sources with ages above $\sim$ 50~Myr, the evolutionary tracks are largely insensitive to $f_{esc}$. In contrast, the bluest tail regions lie closer to the evolutionary tracks with high $f_{esc}$ ($\geq0.75$) in the CCD. We note that dust attenuation can also shift sources in the CCD, as illustrated by the reddening vector. However, the nebular attenuation derived from MUSE spectroscopy (A$_{H\alpha}$ $\sim$ 0.08 - 0.44 mag, see Sect.~\ref{sec:sed3}) is relatively low. The stellar continuum may experience even less attenuation than the nebular emission \citep{Waldron2023}, further suggesting that dust reddening alone is unlikely to account for the full color spread observed in the diagram. The remaining spread, particularly toward the bluest colors, is better reproduced by variations in nebular emission and $f_{esc}$. We also identify a subset of sources (predominantly from the main body) at the bottom-left of the CCD that lie outside the model tracks (see Sect.\ref{sec:discussion} for further discussion).

\section{SED modeling}\label{sec:sed}
We used the available multiwavelength data to perform SED modeling of the star-forming regions identified in the tail of the galaxy, leveraging the extensive blind surveys carried out in the Virgo cluster region. 
  
\subsection{Identifying sources}
The VESTIGE data show the presence of several H$\alpha$ emitting blobs in the tail of the galaxy. We identify star-forming sources using the optical data from the NGVS and the VESTIGE surveys, so that our dataset includes both actively star-forming regions and regions hosting young to intermediate age stellar populations. We cross-verify our sources with HST data in order to eliminate background galaxies and foreground objects. In an attempt to improve the quality of our study, we also avoid sources with artifacts. Thus, we have 82 tail sources in this set of our analysis, as opposed to the $\sim360$ tail sources identified from the HST data. This significant difference highlights the impact of resolution on star cluster or \hii{} region detection, as lower-resolution data can blend or obscure smaller or fainter clusters that are otherwise distinguishable in high-resolution observations. Of the 82 identified star-forming regions, 15 were detected in VESTIGE, 7 in the available MUSE data, 8, 15, 14, 79, 30, 82, 76, 70, 28, 56, in BaF2, CaF2-1 , F275W, $u$, F475W, $g$, $r$, $i$, F814W, and $z$, respectively. The coordinates of these extraplanar star-forming regions are given in Table~\ref{tab:cigale_output}. 

\subsection{Aperture photometry}
All data are corrected for Galactic extinction assuming $R_V = 3.1$ and $E(B-V) = 0.0347$~mag \citep{Schlafly2011}, with the Galactic correction factor calculated following \cite{Donnell1994}. The fluxes of the different photometric bands are extracted from apertures of size $\geq$\ang{;;1.5}. The aperture size was chosen to be comparable to or larger than the FWHM of the lowest-resolution data (UVIT) in our dataset to encompass most of the source flux across all bands. At the distance of \ic{}, this corresponds to a physical scale of $\geq$96~pc. The flux was then extracted from the defined apertures for each of the photometric bands. We followed the prescription of \citet{Tandon2020}, \citet{Ferrarese2012}, and \citet{Boselli2018a} for UVIT, NGVS, and VESTIGE images, respectively. The local background surrounding each region was estimated by defining an annular aperture surrounding the source. Extra care was taken to ensure that no contaminating sources were included in the background annulus. When this was not possible, the annulus was shifted to exclude contamination while preserving a representative local background. Flux densities and associated errors are listed in Table \ref{tab:phot}.

We note here that the high resolution HST images reveal that several regions of our sample consist of more than a single compact source that remain unresolved in the low-resolution datasets (for example, see Fig.~\ref{fig:f475_image}). In rare cases, red contaminants are also present within the photometric apertures. Because masking these contaminants in the lower-resolution images would require large masks that significantly overlap the target region, we retain the original apertures to preserve consistency across the datasets, while acknowledging that the presence of such contaminants may affect the derived physical properties. 

\subsection{Multiwavelength modeling}\label{sec:sed3}
We estimate the age and stellar mass ($M_{\ast}$) for each of the star-forming regions identified in the RPS tail using the CIGALE SED modeling code \citep{Boquien2019}. Table \ref{tab:cigale_param} summarizes the parameters used to perform modeling. We adopt an instantaneous burst SFH, implemented by setting the e-folding time ($\tau$) to $10^{-10}$~Myr and without any additional burst (i.e., the burst strength, $f_{burst}$ = zero). This assumption is consistent with the star-forming region in the RPS tail, which is expected to form over short timescales. We assume a Salpeter IMF, \cite{bc2003} stellar populations, and an attenuation curve based on \cite{Calzetti2000}. We tested the impact of the assumed IMF by comparing results obtained with a Salpeter and a Chabrier IMF. $M_{\ast}$ derived with a Chabrier IMF were found to be systematically lower by $\sim$0.23 dex, while the ages remain unchanged, indicating that the relative trends and conclusions discussed later are not affected by the choice of IMF. \citet{Fumagalli2011} estimated the age of star-forming regions in the RPS tail of the galaxy to be between 80~Myr and 390~Myr through SED fitting. Following this estimate and considering an upper limit, we adopt an age range from 1~Myr to 450~Myr for the main stellar population. For regions with available MUSE spectroscopy, we independently estimate the nebular attenuation using the Balmer decrement and incorporate this value, together with the H$\alpha$ and H$\beta$ emission line fluxes, as additional constraints in the CIGALE SED fitting. The attenuation is computed following \citet{Bolatto2017} 
\begin{equation}
    A_{H\alpha} = 5.86\log \left(\frac{F_{H\alpha}}{2.86\,F_{H\beta}}\right),
\end{equation}
where $F_{H\alpha}$ and F$_{H\beta}$ are the observed H$\alpha$ and H$\beta$ fluxes. The coefficient in the equation follows from the  \citet{Cardelli1989} extinction law and 2.86 is the intrinsic Balmer decrement for case B recombination \citep{Osterbrock2006}. All fluxes were estimated in units of mJy as required by CIGALE. 
\begin{table}[!htbp]
    \centering
    \caption{Input parameters for CIGALE.}
     \label{tab:cigale_param}
    \begin{tabular}{cc}
    \hline
        Parameter & Value \\
        \hline
        $\tau$ & $10^{-10}$~Myr\\
        $f_{burst}$ & 0 \\
        Stellar population model & (1) \\
        Extinction law & (2) \\
        IMF & Salpeter \\
        Metallicity & 0.004, 0.008 \\
        Age & 0$-$450~Myr, interval 1~Myr \\
        $E(B-V)$ & 0-0.4~mag \\
        UV bump amplitude & 0.0,1.5,3.0 \\
        Ionization parameter & $-3.4$ - $-2.6$, interval 0.1 dex\\
        \hline
    \end{tabular}
    \tablebib{(1) \citet{bc2003};
    (2) \citet{Calzetti2000}.}
\end{table}
CIGALE operates by generating a grid of models based on the input parameters, we thus built a grid of 2430000 models (see Table \ref{tab:cigale_param}). The derived SFRs are not informative in this context, as the Bayesian estimates systematically converge toward negligible values ($\approx$ 0). This behavior is expected given that the adopted SFH effectively corresponds to an instantaneous burst, for which the present day SFR is not meaningful. In such short-lived SF episodes, the concept of a continuous SFR over typical calibration timescales breaks down. We therefore restrict our analysis to $M_{\ast}$ and ages. The $M_{\ast}$ and ages estimated by CIGALE for each region are given in Table \ref{tab:cigale_output}.

\begin{figure}[!htbp]
    \centering
    \includegraphics[width=\columnwidth]{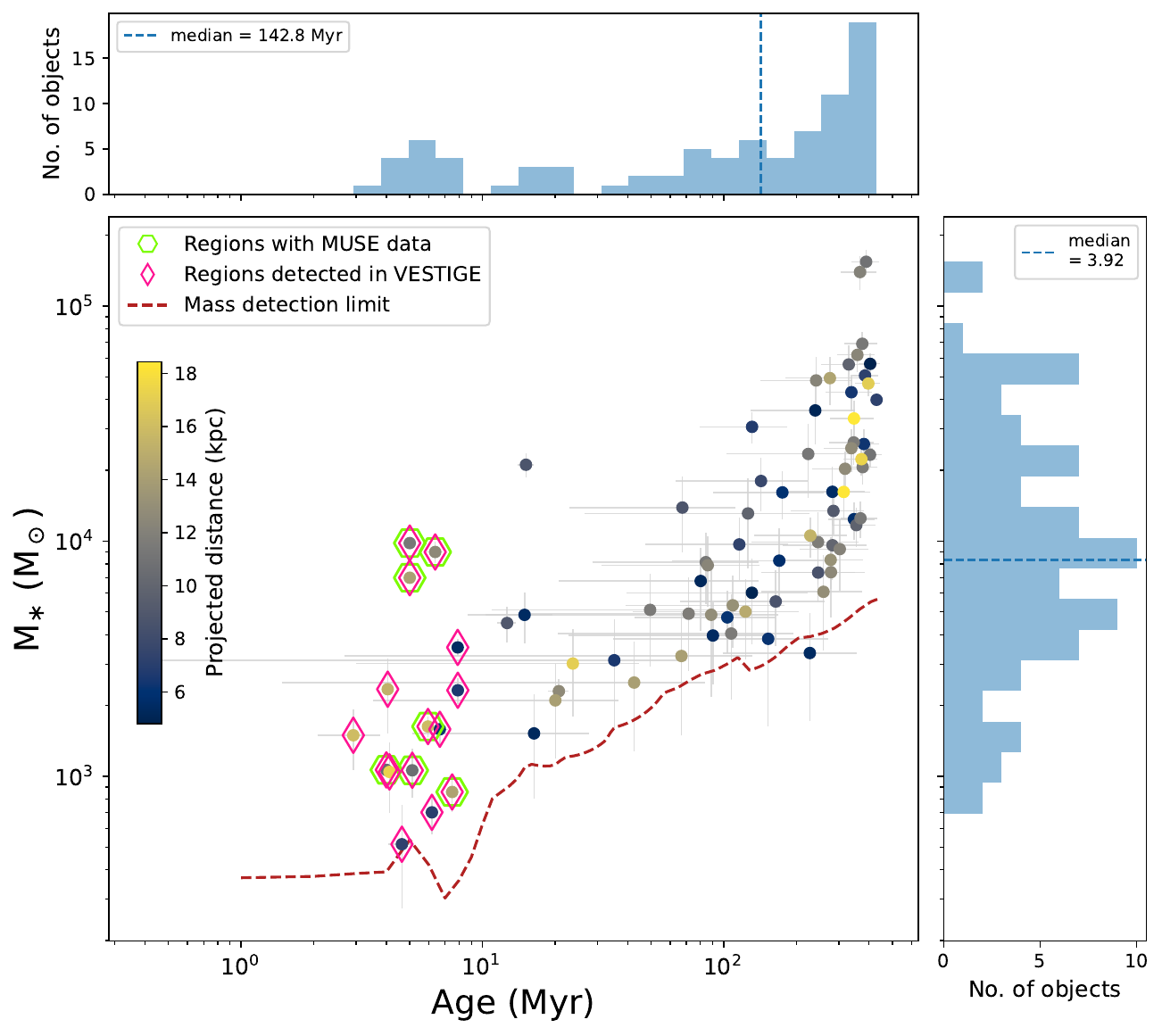}
    \caption{Stellar mass vs age plot for the extraplanar \hii{} regions identified in the RPS tail of the galaxy \ic{}. The points are color coded according to their projected distance from the galaxy. The regions detected in the VESTIGE H$\alpha$ image are represented with deep pink thin diamond shape. The lime green hexagons depicts the regions for which we have MUSE data available. The red dashed line represents the estimated stellar mass detection limit. The upper and right-hand panels show the age and stellar mass distributions, respectively, with the dashed blue lines indicating their median values. }
    \label{fig:Mstarvsage}
\end{figure}

In Fig.~\ref{fig:Mstarvsage} we present the $M_\ast$ as a function of age for the star-forming regions in the RPS tail of the galaxy. The corresponding age and $M_{\ast}$ distribution are shown in the upper and right-hand panels, respectively. The sample has a median age of $\sim$143 Myr and a median stellar mass of log(M$_\ast$/M$_\odot$) = 3.92.
The $M_{\ast}$ range from approximately $\sim10^{2.5}$~M$_\odot$ to $10^5$~M$_\odot$, with $\sim63\%$ of the regions having $M_{\ast}$ between $10^{3.5}$~M$_\odot$ to $10^{4.5}$~M$_\odot$ and very few reaching $10^5$~M$_\odot$. This indicates that the majority of our sample have  M$_\ast\sim10^{4}$~M$_\odot$, comparable to those of giant \hii{} regions, low-mass star clusters, and the upper mass range of embedded clusters \citep{Kennicutt1984,Bresolin1997, Lada2003, Calzetti2015, Boselli2018b}. Our $M_\ast$ estimates are similar to previous work on the RPS tail of the galaxy \citep{Fumagalli2011}. The age span approximately 1 to 450~Myr, with a significant  peak at younger ages ($\leq50$~Myr), indicating a recent burst of SF in the stripped gas and ongoing SF in the tail of the galaxy, consistent with the observed H$\alpha$ emission, followed by a flatter distribution at intermediate ages. A relative deficit of objects is observed around $\sim200$~Myr, in the age distribution. This feature is likely caused by the low number statistics and selection effects rather than reflecting a true absence of SF at these epochs. We also note that the lack of near-infrared or far-infrared coverage in our data reduces our sensitivity to older stellar populations and may contribute to the observed age distribution. Thus, the overall pattern indicates a predominantly young cluster population with few massive or evolved systems. 

We note that most of the detected star clusters are concentrated around intermediate masses, as is also revealed in Fig.~\ref{fig:Mstarvsage}. At young ages ($\leq 10$~Myr), the sample is dominated by low to intermediate-mass regions, while older regions tend to populate progressively higher stellar masses. The regions detected in VESTIGE and those with available MUSE data, both tracing H$\alpha$ emission, are found at lower ages, as expected for sources associated with ongoing SF. Additionally, we observe a lack of low-mass star-forming regions in our sample, which is consistent with the $M_\ast$ detection limit of the data, indicated by the red dashed line. We estimated the limit by converting the flux sensitivity of the observations, derived from the noise measure in source-free regions, into $M_\ast$ as a function of age using the same stellar population models adopted in the SED fitting. At each age, the most conservative mass limit was adopted across all available bands. 

\section{Discussion}\label{sec:discussion}

\subsection{Stellar population from HST colors}\label{subsec:disc_ccd}
The CCD from HST data, shown in Fig.~\ref{fig:ccd}, offers an independent view of stellar populations of the star-forming regions identified in the main body and tail of the galaxy, although they rely on the assumptions adopted in the stellar population models. In particular, the UV-optical colors are sensitive to recent SF and allow us to constrain the stellar population with dominant contribution to the integrated light of each region.

Regions in the tail are predominantly bluer, consistent with a young stellar population, as commonly observed in the tails of RPS or perturbed systems \citep{Sun2010, Yoshida2008, Boselli2018b}. In contrast, regions in the main body display redder colors, which could be due to a combination of older stellar population and increased dust attenuation. However, potential selection effects, such as increased crowding and different detection sensitivities in central regions, could also influence the observed color distribution. Comparison with stellar evolutionary tracks indicates that models with low $f_{esc}$ values are able to reproduce most of the redder sources, but they fail to account for the blue regions. These blue tail regions are better explained with models adopting higher $f_{esc}$ values, suggesting that a significant fraction of the ionizing photons may escape from these regions. This behavior may be related to the disturbed and turbulent conditions expected in stripping environments, where hydrodynamical instabilities and mixing processes can produce a porous ISM structure that facilitates the escape of ionizing photons \citep{Roediger2008,Boselli2022}.  We also identify a subset of sources that lie outside the model tracks toward the bottom-left of the CCD, indicating that their colors are not fully reproduced by the adopted single-age stellar population models. 

The color distribution shown in Fig.~\ref{fig:hist_color} provides a complementary view of the HST CCD by quantifying the separation between compact star-forming regions in the main body and those in the RPS tail. While the CCD illustrates the relative locations of individual regions in color-color space, the histograms emphasize the systematic shift in the underlying populations of the main body and tail regions. Importantly, the presence of UV-detected compact sources with moderately red UV-optical colors indicates that SF in the main body has not been uniformly quenched at all timescales, but that the most recent episodes traced by massive, ionizing stars are no longer present. We also identify a small number of red sources within the tail region. Some of these objects may be contaminants or background sources; however, the presence of an underlying red stellar population in the tail of \ic{} has been previously reported by \citep{Kenney2014}, a further analysis using our deeper NGVS and VESTIGE imaging is required to robustly assess its significance. This raises the possibility that at least a fraction of the red tail sources may be physically associated with the system, potentially tracing earlier episodes of SF. Together, the CCD and the color distribution reinforce a coherent picture in which the actively star-forming component of  \ic{} is now largely confined to the RPS tail, whereas the main body hosts a more evolved population of compact sources with reduced recent SF activity. 

\subsection{Disk quenching due to RPS in \ic{}}
The combination of HST colors and SED-derived properties indicates that \ic{} has current SF in the tail and quenched SF in the disk. The clear separation between stellar populations in the main body and those in the RPS tail indicates that quenching and SF are proceeding in fundamentally different regimes in the same system. Consistent with an ongoing in situ SF scenario, the star-forming regions in the tail exhibit young SED derived ages (mean age of $\sim177$~Myr) and very blue UV-optical and optical colors. The regions for which MUSE data are available also exhibit low electron densities ($n_e\sim10$--$120$~cm$^{-3}$), as inferred from the [S II] $\lambda6716/\lambda6731$ ratio, consistent with SF occurring in the stripped tail under conditions different from those prevailing in the disk prior to stripping. This supports the scenario in which RPS not only removes gas from the galaxy but can also trigger or sustain SF in the stripped material away from the galaxy \citep{Kapferer2009, Tonnesen2012,Steyrleithner2020,Boselli2022}. In contrast, the main body shows systematically redder UV-optical colors, while remaining relatively blue in the optical. This combination suggests a suppression of very recent SF in the disk. The lack of significant H$\alpha$ emission associated with the main body in the VESTIGE data further suggests that the ongoing SF in the disk is currently weak or absent (see Fig.~\ref{fig:vestige_image}). These differences between the tail and the main body emphasize that \ic{} is observed in an advanced stripping stage, where the SF has largely shifted from the disk to the stripped tail.

To constrain the quenching age of the galaxy, we model the broadband SED of the main body using CIGALE, adopting a delayed SFH followed by an abrupt truncation. The model assumes an $e$-folding timescale $\tau$ ranging from 1 to 20~Gyr, a quenching age between 10~Myr and 1~Gyr, and a fixed onset of star formation at 13.5~Gyr. Although $\tau$ is poorly constrained, the probability distribution function of the quenching age peaks at 150 - 200~Myr and rapidly declines beyond $\sim200$~Myr. This estimate is broadly consistent with both the quenching timescale inferred by \cite{Fumagalli2011} and with the predominantly young ages of the stripped tail star-forming regions, despite the larger uncertainties for ages of a few hundred Myr. However, we note that the inferred quenching timescale depends on the adopted SFH parameterization. Furthermore, our estimate is subject to additional uncertainty arising from the relatively low S/N in the UV bands and the assumption of negligible internal dust. 

We examined the dependence of color on projected distance from the galaxy center in order to test for signatures of gradual outside-in quenching. Within the galactocentric radii spanned by the star-forming regions detected in the main body of the galaxy, no clear trend is observed between the UV-optical color and the projected distance (Figure \ref{fig:color_grad}). Although the optical color shows at most a weak tendency toward the redder values at larger radii, this trend is not sufficiently strong or uniform to be interpreted as clear evidence for progressive outside-in quenching. We further explored the presence of radial trends in the derived ages of the regions in the main body, which could provide complementary constraints on the quenching timescales. However, no radial trend was observed for the derived ages. Instead, the absence of a pronounced UV-optical gradient, together with the lack of a clear radial age dependence, could suggest that SF in the main body has been truncated rapidly, rather than fading gradually from the outskirts inward. Such rapid truncation is expected in low-mass systems such as \ic{}. Owing to their shallow gravitational potential, the ISM in dwarf galaxies is less tightly bound and therefore more susceptible to efficient removal of gas by RPS \citep{Mori2000,Tonnesen2009,Boselli2008a,Boselli2022}. Observational studies suggest that gas stripping in cluster dwarf galaxies can occur on timescales of a few hundred Myr \citep{Kleiner2023}, leading to an abrupt cessation of SF across much of the galaxy. In this scenario, any intermediate phase characterized by smooth radial color gradients would be short-lived and may no longer be observable by the time the system reaches its current evolutionary state. Continuous gas removal by RPS may also limit the growth and long term survival of star-forming clouds in the tail, contributing to the predominance of young and low-mass stellar systems. In this scenario, the combined effects of low SF efficiency and ongoing stripping can truncate SF before more massive bound clusters are formed. 

In addition, our analysis is inherently limited to UV-detected star-forming regions. Fully quenched regions, particularly in the outer disk, would naturally drop out of this selection and could manifest as an absence of detected sources rather than as redder colors. This selection effect further reduces the visibility of smooth radial gradients. Together, these observations support a scenario in which SF in the disk has already been largely shut down. Overall, the lack of a strong radial color gradient in the main body of IC 3418, together with the pronounced contrast between the quenched disk and the actively star-forming tail, supports a scenario in which RPS has acted rapidly and efficiently. \ic{} therefore appears to represent a late-stage extreme example of environmental quenching, where SF in the disk has been abruptly truncated while continuing in the stripped material downstream. 

\subsection{Stellar masses and ages from SED modeling\label{sec:disc_sed}}
Although CCDs offer useful qualitative constraints on the stellar population, SED modeling is necessary for a quantitative characterization of the star-forming regions. The predominance of young and relatively low-mass systems suggests that SF in the stripped material proceeds through short-lived, localized episodes rather than sustained cluster growth. Similar young stellar populations have also been identified in the RPS tail of the more massive galaxy NGC 4254 \citep{Boselli2018b, Boselli2026}, indicating that this bursty localized mode of SF in stripped gas is not restricted to low-mass systems such as \ic{}. The absence of a substantial population of massive clusters indicates that the physical conditions in the stripped gas differ markedly from those in galactic disks. In the turbulent environment of the RPS tail, continuous gas removal may limit the long-term growth and survival of star-forming clouds, favoring the formation of low-mass systems and loose associations rather than massive gravitationally bound clusters, as also observed in the RPS tail of NGC 4254 \citep{Boselli2018b}. 

The characteristic $M_\ast$ of the tail regions place them within the mass regime where stochastic sampling of the IMF becomes significant, which could further add to the uncertainties in the derived physical parameters \citep{Luridiana2004}. In such low-mass systems ($M_\ast$ < 10$^4$ M$_\odot$), the upper end of the IMF may be incompletely populated, leading to significant variations in ionizing photon production relative to fully sampled stellar population models, consistent with the observations made for the RPS tail of NGC 4254 \citep{Boselli2018b}. This effect may partly explain the ability of evolutionary tracks with larger $f_{\rm esc}$ to reproduce the observed CCD values of the SF regions in \ic{} (Fig.~\ref{fig:ccd}), as the apparent deficit of nebular emission could arise from the absence of the most massive stars rather than true leakage of ionizing photons. Furthermore, stochastic IMF sampling can introduce additional scatter in the derived ages and $M_\ast$ when using SED fitting that assumes a fully populated IMF. We also observe a deficit of the old low-mass cluster, which may result from a combination of dynamical evolution and observational biases. Low-mass clusters are more susceptible to disruption through tidal effects, stellar feedback, and RPS, whereas older low-mass systems may become too faint to be reliably detected or distinguished from foreground and background contaminants. The high-mass bin here also shows a large drop in frequency, possibly due to SF inefficiency in the stripped gas \citep[see also][]{Boselli2026}. These trends suggest that the formation and survival of clusters could be mass-dependent. However, some of these trends could be influenced by the small sample size (82 identified regions), which could limit the detection of certain cluster populations.

Previous studies of \ic{} reported an age gradient with projected distance from the center of the parent galaxy \citep{Fumagalli2011}, similar to trends observed in other RPS galaxies \citep[residing in different clusters, e.g.,][]{Bellhouse2019, Yoshida2008,Werle2024,Benotto2026}. Such gradients are commonly interpreted as evidence for sequential stripping of gas, with older stellar populations remaining closer to the parent galaxy. In contrast, we do not observe a significant correlation between age or $M_\ast$ with projected distance in the RPS tail of \ic{} (see Fig. \ref{fig:Mstarvsage}), similar to the findings of \citet{Boselli2018b, Waldron2023}. Instead, the cluster properties appear more stochastic, suggesting a more complex formation and evolutionary history of SF in the stripped gas. Recent hydrodynamical simulations presented in \citet{Boselli2026} provide important insight into the dynamical evolution of stripped star clusters, highlighting the need for detailed modeling to interpret the observed properties. 

\subsection{Implications for cluster formation in extreme environments}
\begin{figure*}[!htbp]
    \centering
    \includegraphics[width=1.0\textwidth]{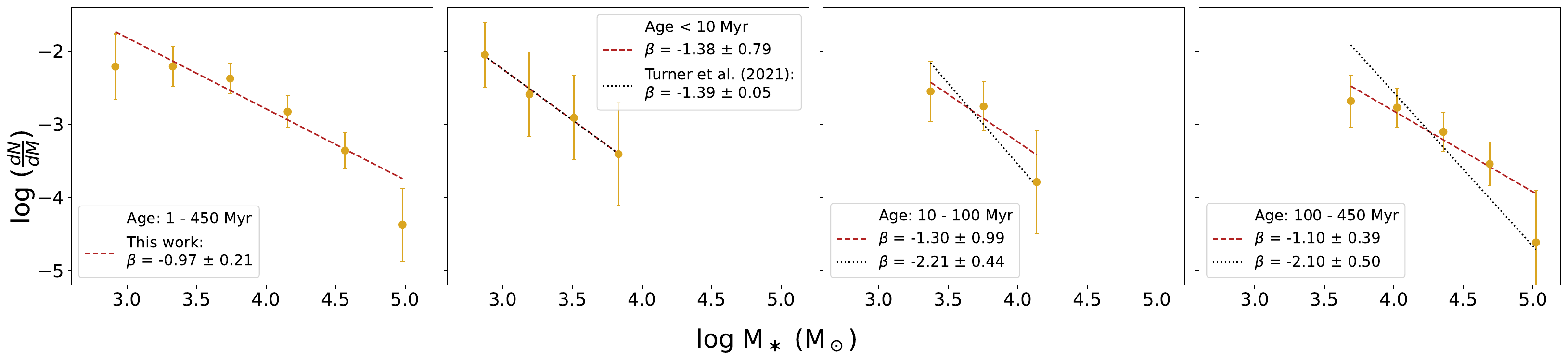}
    \caption{In the first panel we plotted the CMF for the full RPS tail sample. In the remaining panels we present the CMFs for three age bins: less than 10~Myr (second panel), 10--100~Myr (third panel), and 100--450~Myr (fourth panel). In each panel, the dashed red line shows the best fitting power law derived in this work, with the corresponding best fitting value of the power-law exponent $\beta$ indicated in the respective plots. In the second, third, and fourth panels we compare our results to the work of \citet{Turner2021}, shown by the dotted black line and the corresponding $\beta$ values are given in the respective plots.}
    \label{fig:cmf}
\end{figure*}

The cluster mass function (CMF) is well described by a power-law distribution of the form $dN/dM \propto M^\beta$, where the power-law exponent $\beta$ was found to be $-2.0$ for young star clusters \citep{Lada2003,Zwart2010}. Although not all the regions in our sample can be considered as bound star clusters, the resulting mass distribution provides a useful point of comparison with the CMFs reported in the literature. Fig.~\ref{fig:cmf} shows the CMF of the star-forming regions identified in the RPS tail of \ic, constructed using $M_\ast$ derived from SED modeling.
The first panel presents the CMF of the full RPS tail sample of 82 star-forming regions (Sect.~\ref{sec:sed}), while the remaining three panels show the CMFs in three age bins: $<10$~Myr, $10-100$~Myr, and $100 - 450$~Myr. Throughout the full age range, the CMF is well described with a best-fit slope $\beta =- 0.97 \pm 0.21$. This $\rm\beta$ value is significantly shallower than the typical value of $-2.0$ reported for young star clusters in spirals and starburst galaxies \citep{Lada2003, Zwart2010, Krumholz2019}.
The age-binned CMFs also show relatively shallow slopes. For comparison, the power-law fits derived by \citet{Turner2021} are over-plotted in the three age-binned panels (as black dotted lines).

The shallower slopes measured here imply a relatively larger contribution from the higher-mass regions within the mass range sampled. However, the stellar masses of the individual regions in the RPS tail of \ic{} are generally low, and the population does not extend to the massive stellar systems observed in galactic disks and starburst environments. The relatively low masses of the regions and the shallow slope of the CMF therefore represent two distinct characteristics of the population. Numerical simulations of dwarf galaxies by \citet{Steyrleithner2023} show that the CMF can deviate from a simple power law, exhibiting a flattening toward lower cluster masses (<10$^4$~M$_\odot$). They further highlight the importance of mass range probed when interpreting the CMF slopes, particularly since observational studies often do not extend below 10$^4$~M$_\odot$. In RPS tails, SF proceeds in a low-density, turbulent medium composed of gas that has been removed from the galaxy and is no longer confined by a deep gravitational potential. Under such conditions, the formation of bound stellar clusters is expected to be inefficient, as the cluster formation efficiency decreases toward lower gas surface densities \citep{Kruijssen2012}. Consistent with the possibility that the stripped environment can influence the resulting stellar populations, \citet{Giunchi2025} reported $\beta$ values steeper than the canonical value of $-2.0$ for star-forming clumps in the RPS tails of GASP galaxies and discussed enhanced fragmentation in the turbulent stripped gas as a possible explanation. In contrast, the considerably shallower slopes measured in \ic{} do not follow this trend. However, our sample consists of only 82 regions, with substantially fewer objects in the individual age bins, and the derived CMFs are also affected by proximity to the mass-completeness limit. The shallow slopes should therefore be interpreted with caution, as they may be influenced by the limited sample size and completeness effects. A larger sample would be required to determine whether the difference between \ic{} and other RPS systems reflects genuine differences in their star-forming environments or limitations of the present sample.

\subsection{SF in the RPS tails}
Star formation in RPS tails has now been observed in a growing number of cluster galaxies, demonstrating that gas removed from galaxies can remain star-forming under suitable conditions \citep{Fossati2012,Yagi2013,Fossati2016,Boselli2018b, Cramer2019, Boselli2021}. In the case of \ic{}, the star-forming regions identified in the stripped tail are predominantly young and low-mass, indicating ongoing in situ SF in a low-density environment. These properties place \ic{} within the broader class of RPS galaxies hosting tail SF, while also being a low-mass dwarf galaxy in an advanced stripping stage.

Several studies have previously analyzed the RPS tail of the galaxy \ic{} \citep{Hester2010, Fumagalli2011, Kenney2014, Hota2021}. The stellar masses reported by \citet{Fumagalli2011} range from 3.9 $\times$ 10$^4$ to 5.0 $\times$ 10$^5$~M$_\odot$, compared to ($10^{2.8} - 10^{5.2}$~M$_\odot$) in our analysis. This difference could be attributed to their small sample size (12 objects), as well as the difference in image depth, spatial resolution, and wavelength coverage between the two studies. Of the 12 objects, 7 of them have age estimates consistent with ours, while the remaining objects have ages ranging from 500 to 1400~Myr. As discussed in \citet{Kenney2014}, these older ages are probably due to contamination by unresolved background sources, highlighting the importance of high spatial resolution and careful source selection when studying SF in stripped environments. In contrast to what was reported in \citet{Fumagalli2011} and \citet{Kenney2014}, we do not see an age gradient along the tail, which agrees with a lack of blue gradient we observe with the HST data.

\begin{figure}[!htbp]
    \centering
    \includegraphics[width=0.5\textwidth]{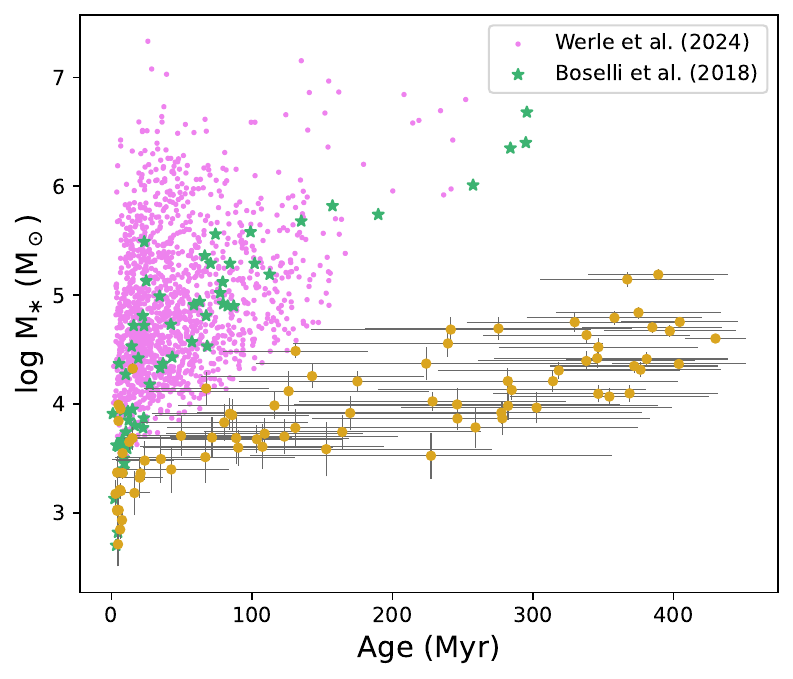}
    \caption{Stellar mass vs age plot. The results from this work are represented with golden circles, and compared to those of \citet[][green stars]{Boselli2018b} and \citet[][pink dots]{Werle2024}.}
    \label{fig:b18}
\end{figure}

When comparing our $M_\ast$ estimates with those reported for star-forming regions in the tail of other RPS galaxies, we find that our estimates are significantly lower than those  derived in some studies \citep[e.g.,][]{Poggianti2019, Yoshida2008}, while they are consistent with the findings of others \citep{Yagi2013, Smith2010, Boselli2018b,Cramer2019}. In Fig.~\ref{fig:b18}, we compare the age-$M_\ast$ distribution of the RPS tail sources in \ic{} with results from previous studies of star-forming regions in the stripped gas, in particular with those presented by \citet{Boselli2018b} and \citet{Werle2024}.
These studies provide the closest comparison to our analysis in terms of the properties derived for individual star-forming regions. Nevertheless, differences in the SED-fitting approaches, including the use of BAGPIPES by \citet{Werle2024} and CIGALE in this work, may introduce systematic uncertainties in the inferred physical parameters \citep[see][for a detailed analysis]{Pacifici2023}, and should therefore be considered when interpreting this comparison. The regions analyzed in this work occupy the low-mass end of the age-mass plane, with typical stellar masses around $\sim 10^4$~M$_\odot$. This places them below the majority of sources studied by \citet{Werle2024}, which extend to significantly higher $M_\ast$ at similarly young ages. However, this difference may partly arise from the different physical resolutions of the observations. Due to its proximity, \ic{} can be studied on considerably smaller physical scales than those probed by \citet{Werle2024}, allowing individual compact star-forming regions to be resolved where more distant observations may identify larger stellar complexes. Compared with the regions studied by \citet{Boselli2018b}, our sample shows a closer overlap in $M_\ast$, but extends to somewhat older ages. This partly reflects the broader age range explored in our SED fitting ($1 - 450$~Myr), compared with the $1 - 300$~Myr range adopted in their study, limiting direct comparison at older ages. In addition, selection effects may contribute to this difference: \citet{Boselli2018b} adopted a NUV based selection, which naturally favors younger, \hii{} region dominated systems and may bias against somewhat older clusters. Despite these differences, the overall location of the regions in the age-mass plane is broadly consistent across studies, supporting a picture in which SF in RPS tails predominantly occurs in young, low-mass systems formed in short-lived episodes. The comparison further reinforces the interpretation that the properties of star-forming regions identified in the RPS tail of \ic{} are representative of SF in low-density stripped environments and are consistent with those observed in other cluster and RPS systems. We also note that only 15 of the identified regions studied in this work are detected in VESTIGE (H$\alpha$), despite a significantly larger fraction being detected in the optical broad bands. A similar mismatch between UV and H$\alpha$ detections has been reported in the stripped tail of NGC 4254 \citep{Boselli2018b}, where several compact regions detected in the UV lack clear H$\alpha$ counterparts. This difference likely reflects both the distinct timescales traced by UV and H$\alpha$ emission and the environmental effects associated with stripping. While UV emission remains detectable for longer periods after the cessation of massive SF, the ionized gas surrounding young stellar populations may also be efficiently removed or dispersed by RPS, thereby reducing the visibility of H$\alpha$ emission. However, unlike NGC 4254, where UV detections dominate over optical detections, the regions in \ic{} are more frequently detected in the optical bands than in the available UV data. This difference may reflect variations in the evolutionary stage of the stripped populations or stochastic sampling effects in low-mass star-forming systems.  

Numerical simulations have shown that the efficiency and mode of SF in the stripped gas are sensitively dependent on the properties of ICM \citep{Tonnesen2009, Tonnesen2012, Kapferer2009}. In particular, a denser ICM can enhance SF in the tail by increasing both the ram pressure exerted on the stripped gas and the external pressure confinement from the surrounding ICM, thereby promoting compression, efficient cooling, and condensation of cold gas clouds. This process provides a natural pathway for SF to occur far away from the galaxy disk. At the same time, the interaction between the stripped gas and the ICM is inherently dynamic and turbulent. Mixing between the cold stripped ISM gas and the hot ICM gas generates shear, instabilities, and turbulence, which can fragment and disperse gas clouds. Simulations indicate that, while moderate mixing can facilitate cooling and cloud formation, excessive mixing becomes destructive \citep{Tonnesen2012}. Once a cloud contains a large fraction of ICM gas, the injected thermal energy and turbulence prevent the cloud from remaining cold and bound, leading to its eventual destruction. In such cases, SF may occur only briefly before the gas reservoir is dispersed. Moreover, when a strong external wind is present, simulations show that the stripped gas can be rapidly removed and star-forming complexes quenched on short timescales \citep[< 10~Myr;][]{Boselli2026}, further limiting the survival of long-lived star-forming regions. 

These competing processes imply that the SF in RPS tails operates within a relatively narrow regime of physical conditions, where external pressure is sufficient to trigger local collapse, but mixing and turbulence have not yet erased density contrasts. For low-mass galaxies such as \ic{}, this balance is likely shifted toward the formation of numerous low-mass star-forming regions rather than massive bound-clusters. The shallow gravitational potential of the galaxy and the relatively low density of its stripped gas make the resulting clouds more susceptible to fragmentation, dilution, and rapid disruption once SF begins. Observationally, this picture is consistent with the properties of the tail regions in \ic{}. The regions occupy the low-mass end of the age-stellar-mass plane and exhibit a broad scatter in age and color at all projected distances along the tail. We do not detect a clear monotonic trend toward bluer colors or younger ages with increasing distance from the galaxy, despite such trends being reported in some other RPS systems. This suggests that SF in the tail of \ic{} is not governed by a simple time sequence along the stripped direction but is instead regulated by local conditions within the stripped gas, including density fluctuations, turbulence, and mixing with the ICM. Taken together, these results support a scenario in which RPS in \ic{} has not only displaced the star-forming material from the galaxy, but also shaped the mode of SF in the tail. External ICM pressure enables the condensation of cold gas and the onset of SF, while turbulent mixing, stellar feedback, and ongoing RPS can disrupt the star-forming clouds and limit the growth and lifetime of individual star-forming regions. The resulting population of compact low-mass and predominantly young regions therefore provides a direct observational signature of SF proceeding under extreme environmental conditions in a stripped, low density medium.  

\section{Conclusions}\label{sec:conclusion}
Compared with many galaxies undergoing RPS, \ic{} represents an extreme case, as it appears to be almost completely stripped of its ISM, owing to its low $M_\ast$ and shallow gravitational potential well. While most studies of RPS systems focus on spiral galaxies, \ic{} is a low-mass dwarf galaxy with a total stellar mass roughly an order of magnitude lower than that of typical spirals. Given that the star-forming regions in RPS tails originate from gas stripped from their parent galaxies, the properties of the parent galaxy may influence the subsequent formation and evolution of these regions.

We present a multiwavelength analysis of star-forming regions in the RPS tail of the Virgo cluster galaxy \ic, combining HST UV-optical imaging and SED modeling to study the physical properties of their stellar population. Using HST UV-optical CCDs, we show that the majority of the tail regions are predominantly blue, consistent with young stellar populations. Comparison with stellar evolutionary tracks indicates that these young tail regions are better explained by models with high f$\rm _{esc}$ values, suggesting that SF in the tail occurs in low-density environments where the ionized gas is likely diffuse. The galaxy is a classic example of extreme RPS, with its main body completely stripped. Hence it is not surprising that regions associated with the main body mainly exhibit redder colors, indicative of older, or more evolved regions with mixed stellar populations. Further analysis of the physical properties of these star-forming regions in the RPS tail using SED modeling shows that they are generally young, with a mean age of $177$~Myr. The $M_\ast$ derived place most of these sources in the low-mass regime, characteristic of giant \hii{} regions and low-mass star clusters. The absence of low-mass old regions is consistent with evolutionary fading and observational incompleteness, rather than indicating an intrinsic truncation of the population.

At present, drawing firm conclusions on how stellar populations form and evolve in such extreme, low-density environment is limited by the small number of detailed studies targeting RPS tail regions. Most existing work concentrates on the main bodies of the stripped galaxies, while the faint, diffuse star-forming regions in the tails remain observationally challenging to detect and characterize. 
A more complete understanding of SF in the RPS environments will require additional observations of different gas phases and high-resolution spectroscopy data to understand the kinematic and physical properties of the stellar and gaseous components. Expanding the sample of well studied RPS tail systems is therefore essential. In this context, detailed case studies provide valuable insights and contribute to the still limited observational census of SF in extreme, low density environments.
\section*{Data availability}
The full versions of Tables \ref{tab:cigale_output} and \ref{tab:phot} are available  in 
electronic form at the CDS via anonymous ftp to cdsarc.u-strasbg.fr (130.79.128.5) or via \url{http://cdsweb.u-strasbg.fr/cgi-bin/qcat?J/A+A/}.
\begin{acknowledgements}
We thank the anonymous referee for their constructive comments and suggestions that helped improve the clarity and quality of the manuscript. NK acknowledges support from the Programa de doctorado en Astrofísica y Astroinformática of Universidad de Antofagasta. NK also acknowledges financial support from Agencia Nacional de Investigación y Desarrollo (ANID) through the national doctoral scholarship No. 21240750. MB acknowledges support by the ANID BASAL project FB210003. This work was supported by the French government through the France 2030 investment plan managed by the National Research Agency (ANR), as part of the Initiative of Excellence of Université Côte d’Azur under reference No. ANR-15-IDEX-01. MB also acknowledges support from the French National Research Agency (ANR), grant ANR-24-CE92-0044 (project STARCLUSTERS). MS acknowledges the support for the HST program 12756 that was provided through grants from the STScI under NASA contract NAS5-26555. MS also acknowledges the support from the NSF grant 2407821. We are grateful to the whole CFHT team who assisted us in the preparation and in the execution of the observations and in the calibration and data reduction: Todd Burdullis, Daniel Devost, Bill Mahoney, Nadine Manset, Andreea Petric, Simon Prunet, Kanoa Withington.
\end{acknowledgements}

\bibliographystyle{aa} 
\bibliography{bibliography} 

\onecolumn
\appendix
\raggedbottom
\section{Supplementary imaging of \ic{}}
\begin{figure}[H]
    \includegraphics[width=0.95\textwidth]{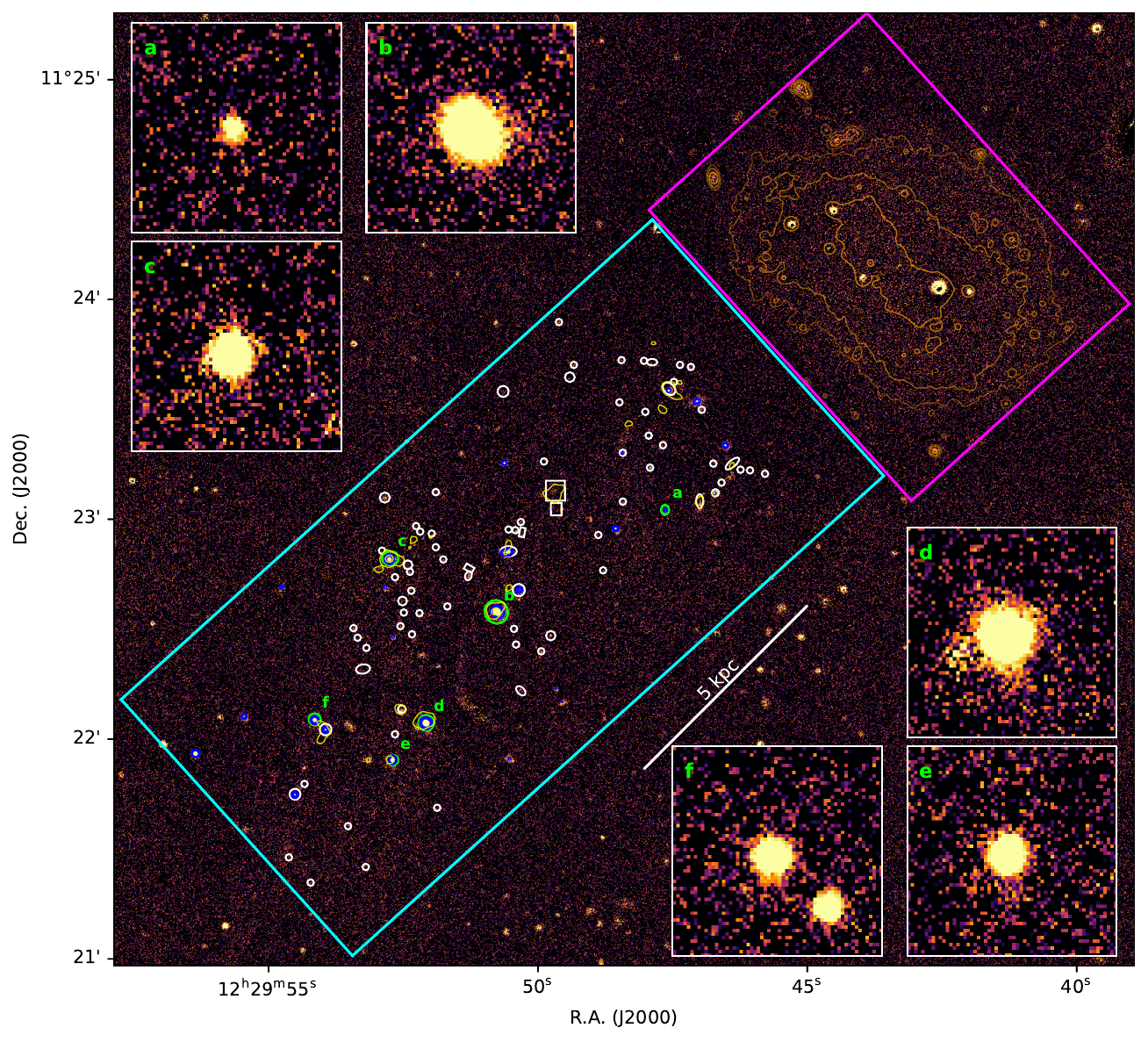}
    \caption{VESTIGE H$\alpha$ image of the galaxy \ic{}. The star-forming regions identified in the RPS tail of the galaxy are marked in white. A subset of the regions, highlighted in green, are displayed as zoomed-in cutouts within the figure to illustrate their morphology. The magenta and cyan boxes indicate the regions adopted as the main body of the galaxy and the RPS tail, respectively. The orange contours trace the stellar distribution in the main body using the NGVS $i$ band image, while the white and blue contours trace the UV and H$\alpha$ emission in the tail observed with UVIT FUV and VESTIGE H$\alpha$, respectively.. The arrow (shown in violet) indicate the projected direction toward the center of the Virgo cluster.}
    \label{fig:vestige_image}
\end{figure}
\begin{figure}[H]
     \includegraphics[width=0.95\textwidth]{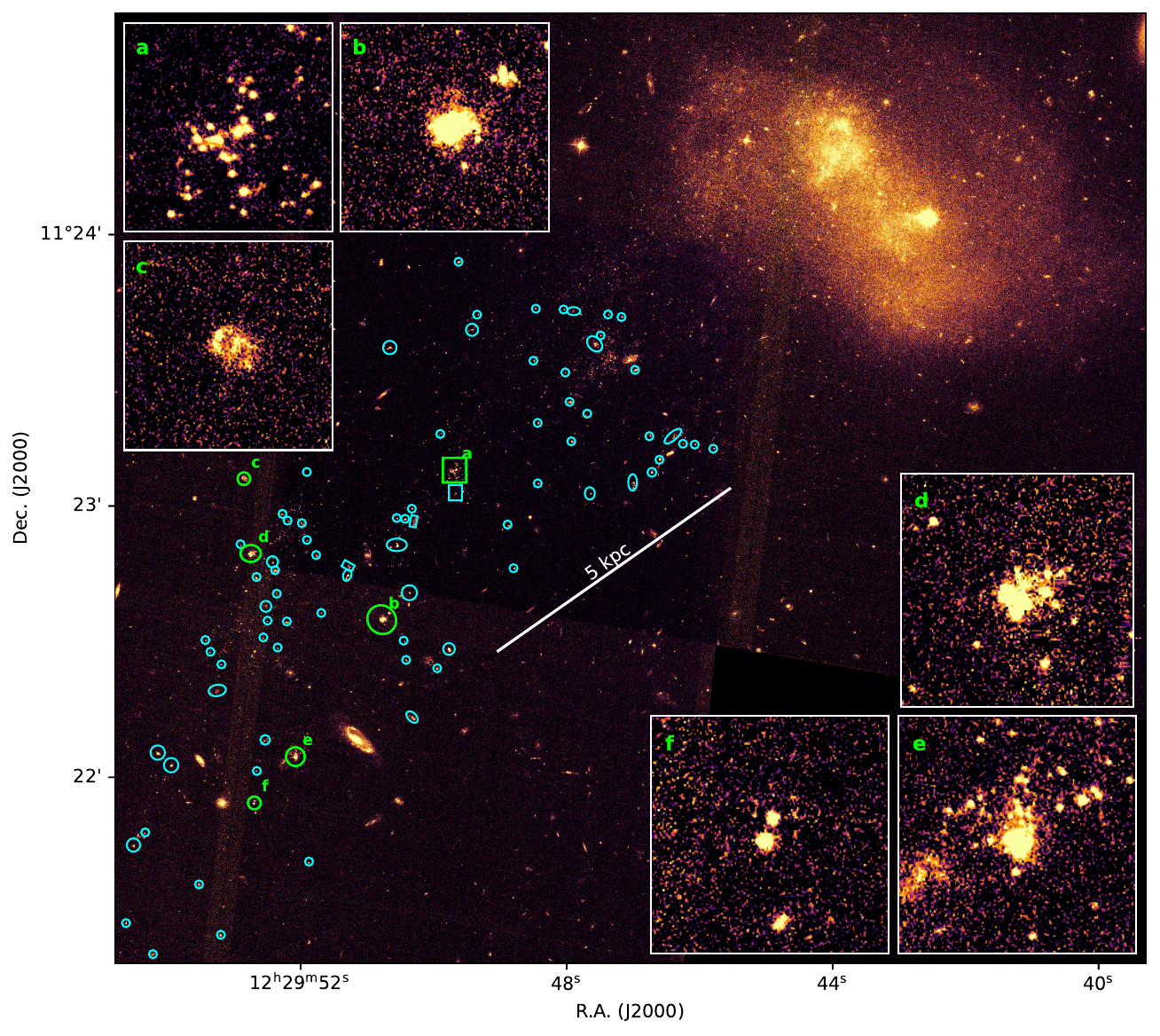}
    \caption{HST F475W image of the galaxy \ic{}. The star-forming regions identified in the RPS tail of the galaxy are highlighted  in cyan. The regions highlighted in green are shown in the zoomed-in cutouts.}
    \label{fig:f475_image}
\end{figure}
\subsection{Colors as a function of projected distance}
\begin{figure}[H]
    \includegraphics[width=0.95\linewidth]{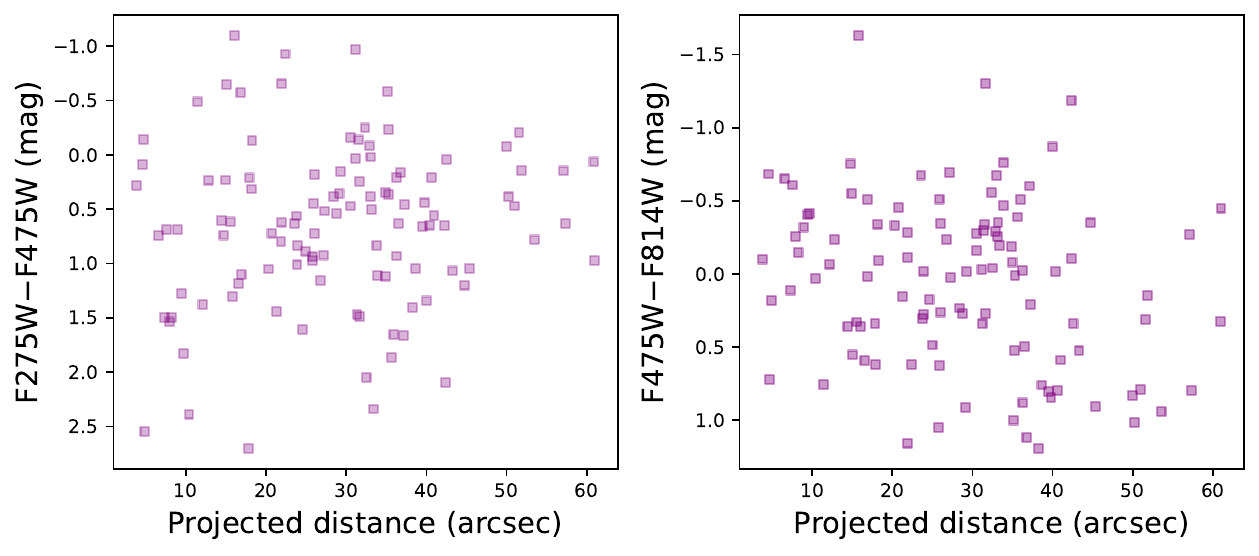}
    \caption{UV-optical (left) and optical (right) colors of the star-forming regions in the main body of \ic{} as a function of projected galactocentric distance.}
    \label{fig:color_grad}
\end{figure}
\section{Example MUSE spectra}
\begin{figure}[H]
\includegraphics[width=0.95\linewidth]{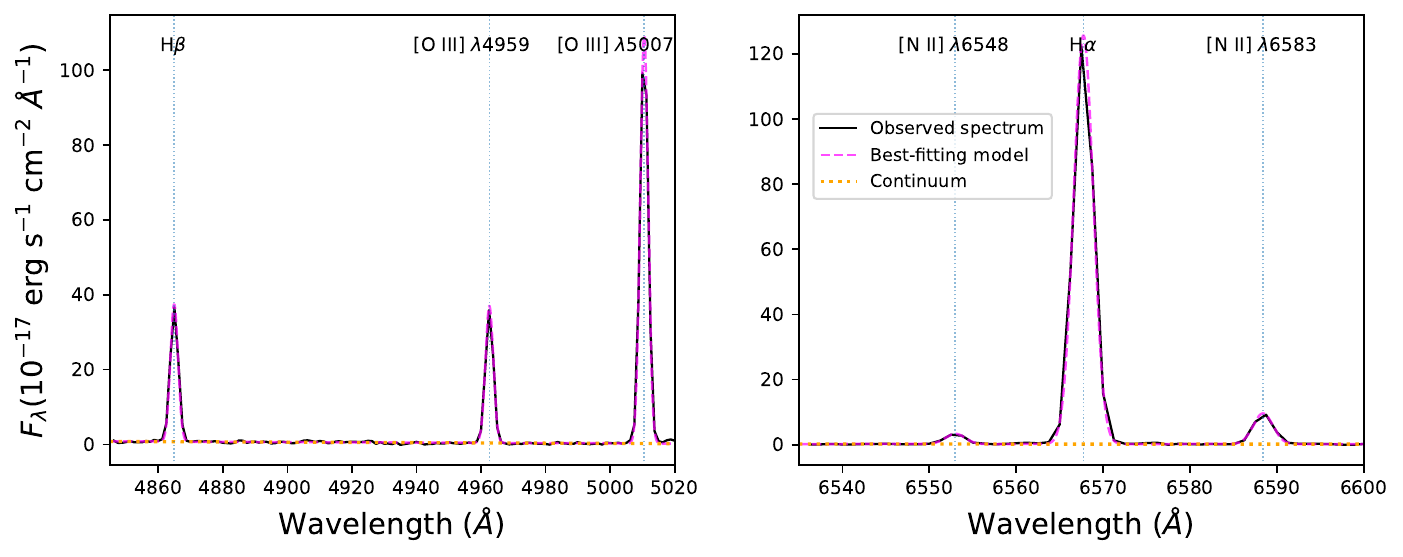}
    \caption{Example fitted MUSE spectra for a star-forming region in the RPS tail of \ic{}. The left panel shows the H$\beta$ and [O III]$\lambda$ 4959, $\lambda$5007, while the right panel shows [N II]$\lambda6548$, H$\alpha$, and [N II]$\lambda6583$. The observed spectrum is shown in black, he best-fit model by the magenta dashed line and dashed orange line represents the continuum.}
    \label{fig:muse_spectra}
\end{figure}
\twocolumn
\section{SED analysis of the star-forming regions}
\subsection{Reliability of SED derived ages and $M_\ast$}
\begin{figure}[!htbp]
    \centering
    \includegraphics[width=\columnwidth]{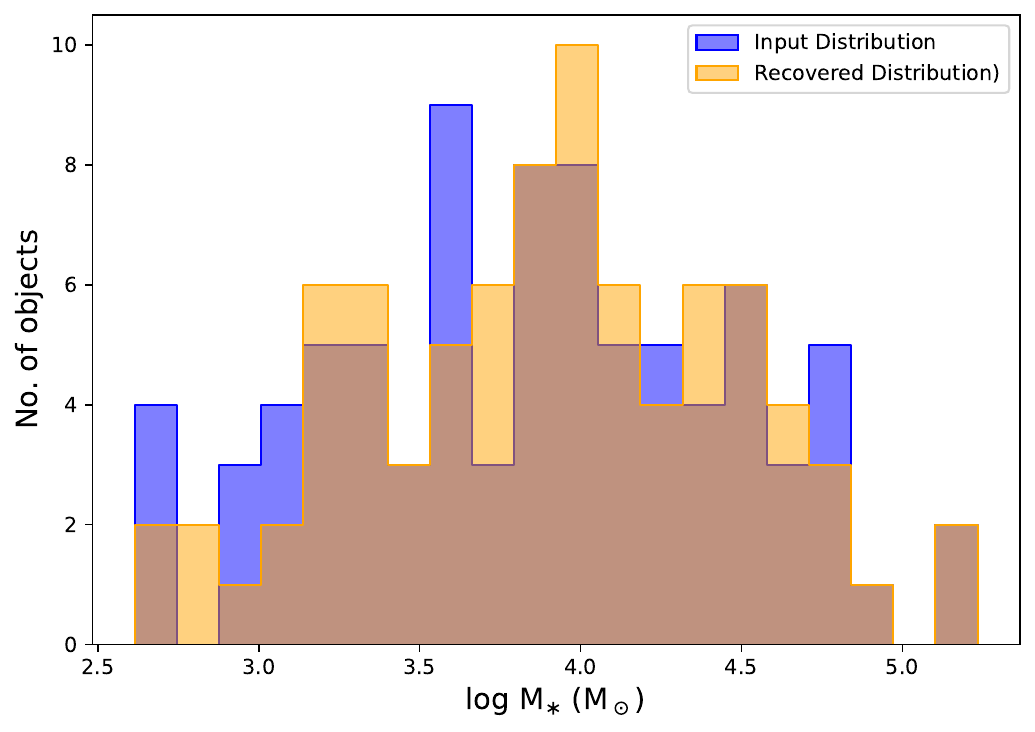}
    \includegraphics[width=\columnwidth]{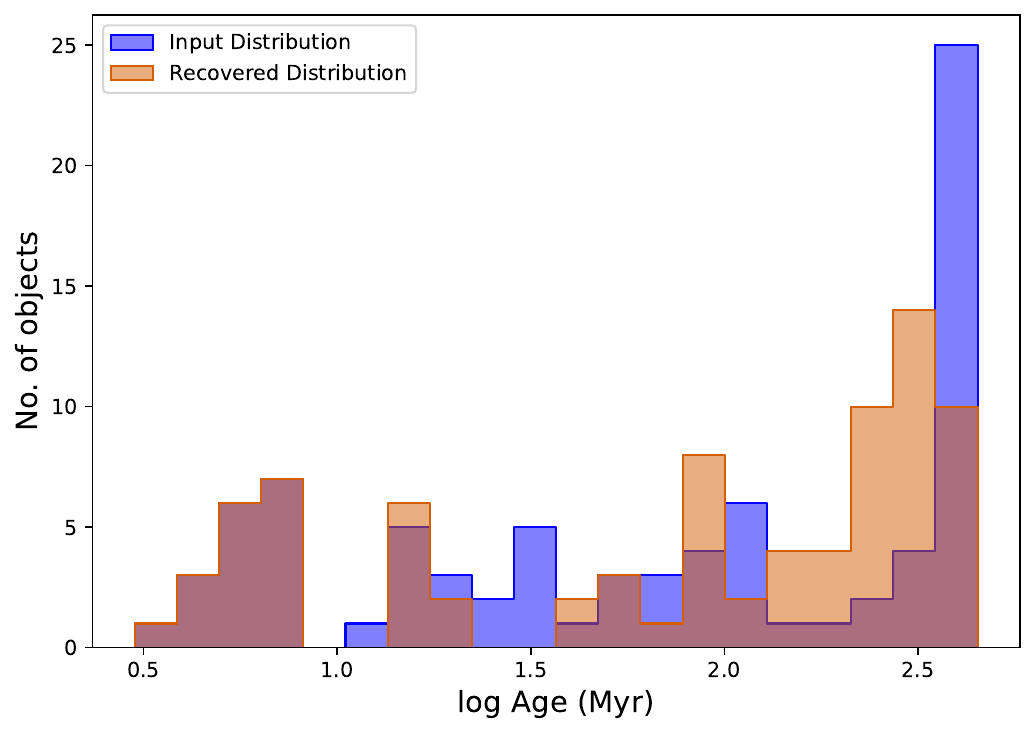}
    \caption{Comparison between the input $M_\ast$ (upper panel) and age (lower panel) distribution and those recovered from the synthetic models. The input distributions are shown in blue and the recovered distributions in orange. }
    \label{fig:true_recvrd}
\end{figure}

To assess the robustness of the physical parameters inferred from the SED modeling, we compared the recovered ages and $M_\ast$ distribution with the intrinsic distributions obtained from synthetic models, as shown in Fig.~\ref{fig:true_recvrd}.
We do so by creating a photometric mock catalog using the CIGALE best-fit model fluxes as the intrinsic true values. 
For each source, the model fluxes were perturbed by introducing  Gaussian noise equivalent to the standard deviation corresponding to the observational uncertainty derived from our photometry. We then refit this mock catalog with the same SED parameters as in Table \ref{tab:cigale_param} to evaluate the recovery of physical properties under realistic noise conditions. For the age distribution, the recovered values broadly reproduce the overall shape of the intrinsic distribution, indicating that the CIGALE reliably captures the dominant age trends of the sample. In particular, the recovery is robust at young ages, where the SEDs are strongly constrained by UV emission, and when present, nebular contributions. At older ages, however, the recovered distribution shows a reduced sensitivity, with a tendency to smooth or under-represent intermediate and old populations. This behavior reflects the fading of stellar populations with time and the limited ability of UV-optical SEDs to discriminate between older ages once the contribution from massive stars and nebular emission has diminished. We therefore caution the reader that age estimates at $\geq100$~Myr are associated with larger uncertainties and should be interpreted with care. A similar trend is observed for the $M_\ast$ distribution. While the recovered masses reproduce the characteristic mass scale of the star-forming regions, deviations from the intrinsic distribution becoming more evident at the low-mass end. As stellar population age and fade, low-mass regions rapidly fall below the detection limits, leading to under-representation of low-mass systems at older ages in the recovered distributions. This effect is further compounded by the limited wavelength coverage of the SEDs, which reduces sensitivity to evolved stellar populations.

These comparisons indicate that the SED-derived age mass distribution reliably describes the dominant properties of the tail regions, particularly at young ages and higher masses. However, the detailed structure of the distributions at intermediate and old ages, as well as at the low and high-mass end, is influenced by observational incompleteness and modeling limitations. Consequently, features such as the decline toward older ages or the absence of low-mass, old regions should be interpreted with caution and not necessarily as intrinsic characteristics of the underlying stellar populations.
\subsection{Properties of star-forming regions} 
\begin{table}[H]
    \centering
    \small
    \caption{Derived properties of star-forming regions.}
    \label{tab:cigale_output}
    \begin{tabular}{ccccc}
        \toprule
        Region & RA & DEC & log $M_\ast$  & Age  \\
        & (J2000) & (J2000) & (M$_\odot$) & (Myr) \\
        \midrule
       1 & 12:29:47.17 & +11:23:41.8 & $4.80\pm0.05$ & $404.44\pm41.49$ \\
        2 & 12:29:47.38 & +11:23:42.4 & $3.80\pm0.17$ & $130.84\pm91.21$ \\
        3 & 12:29:46.97 & +11:23:30.1 & $4.60\pm0.12$ & $239.47\pm110.16$ \\
        4 & 12:29:47.49 & +11:23:37.7 & $3.20\pm0.20$ & $16.37\pm11.26$ \\
        5 & 12:29:45.80 & +11:23:12.7 & $3.80\pm0.17$ & $80.26\pm59.55$ \\
        6 & 12:29:46.07 & +11:23:13.6 & $3.60\pm0.16$ & $90.21\pm67.5$ \\
        7 & 12:29:46.40 & +11:23:15.4 & $3.70\pm0.11$ & $14.95\pm4.61$ \\
        8 & 12:29:47.58 & +11:23:35.8 & $3.50\pm0.04$ & $7.9\pm0.31$ \\
        9 & 12:29:47.89 & +11:23:43.1 & $4.20\pm0.12$ & $282.1\pm103.32$ \\
        10 & 12:29:46.25 & +11:23:13.8 & $3.50\pm0.21$ & $227.39\pm128.56$ \\
        \bottomrule
    \end{tabular}   
     \tablefoot{ Only first 10 entries are shown here; the full Table is available in the online material}
\end{table}
\onecolumn
\subsection{Example SED fits}
\begin{figure}[H]
    \centering
\includegraphics[width=0.80\textwidth]{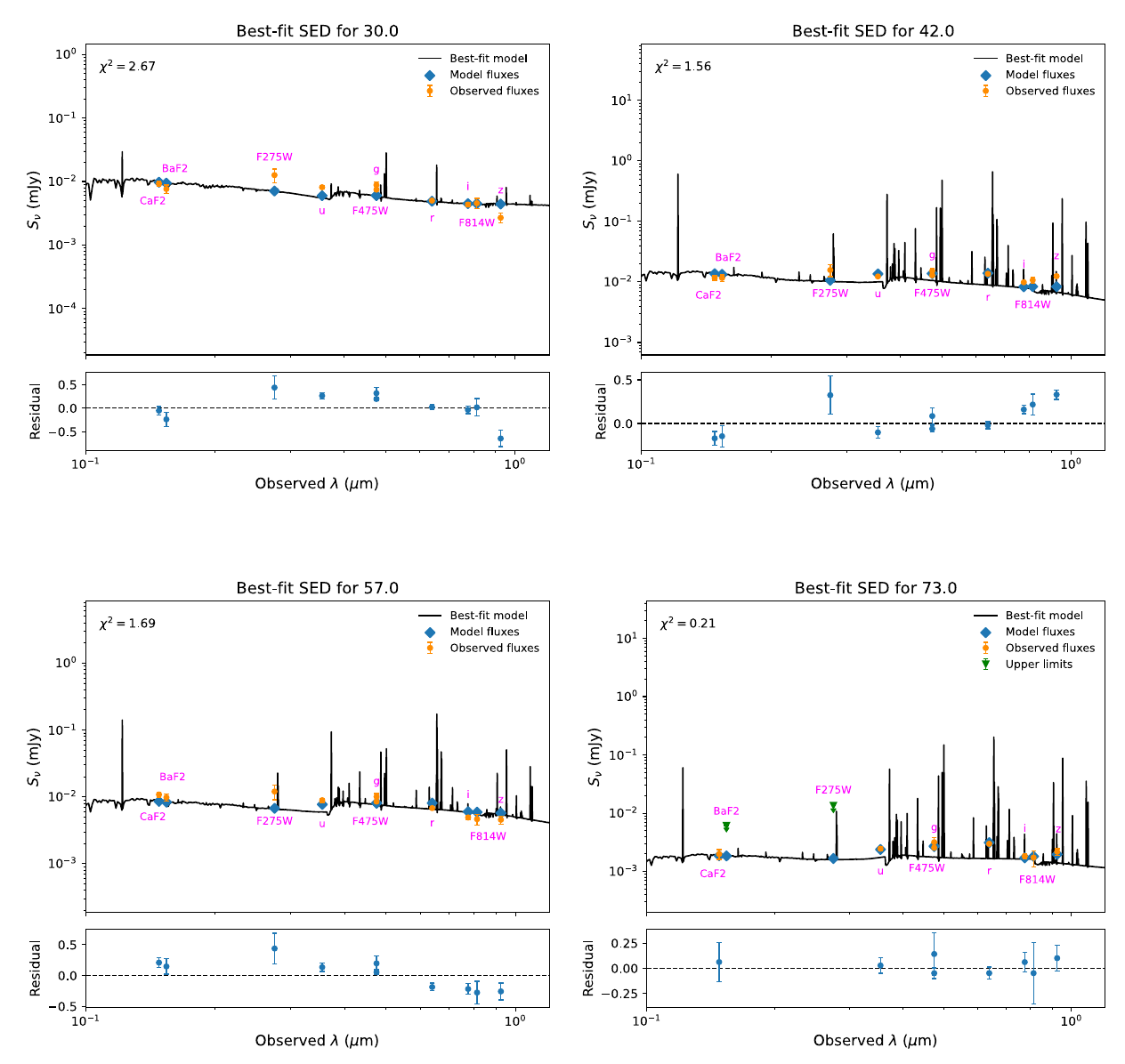}
    \caption{Example SED fits for four star-forming regions in the RPS tail of \ic{}, selected based on their robust multiwavelength detections, with measurements available in all or most of the observed bands. The observed fluxes (orange circles with error bars) with upper limits (shown in green) where applicable are shown along with the best-fitting CIGALE models (blue diamonds).}
    \label{fig:eg_sed}
\end{figure}

\subsection{Photometric catalog}
\small
\setlength{\tabcolsep}{0.5pt}
\begin{longtable}{c*{11}{c}}
\caption{Observed flux densities of star-forming regions.}
\label{tab:phot}\\
\toprule 
Region & CaF2-1 & BaF2 & F275W & u & F475W & g & r &  H$\alpha$ & i & F814W & z \\
 &  ($\mu Jy$) & ($\mu Jy$) & ($\mu Jy$) & ($\mu Jy$) & ($\mu Jy$) & ($\mu Jy$) & ($\mu Jy$) & (10$^{-19}$ W m$^{-2}$) & ($\mu Jy$) & ($\mu Jy$) & ($\mu Jy$) \\
\midrule
\endfirsthead
\endhead
\endfoot
\bottomrule 
\multicolumn{12}{l}{\parbox{\linewidth}{
\tablefoot{Only first 10 entries are shown here; the full table is available in the online material.}}}\\
\endlastfoot
1 & $<0.19$ & $<-0.14$ & $<1.93$ & $0.35\pm0.05$ & $1.91\pm0.51$ & $1.25\pm0.08$ & $1.79\pm0.11$ & $<0.98$ & $2.08\pm0.13$ & $2.17\pm0.58$ & $2.02\pm0.16$ \\
2 & $<0.56$ & $<0.75$ & $<3.77$ & $0.29\pm0.04$ & $<3.46$ & $0.48\pm0.05$ & $0.34\pm0.07$ & $<0.68$ & $0.60\pm0.09$ & $<3.07$ & $<1.10$ \\
3 & $<0.83$ & $<0.72$ & $<1.88$ & $0.84\pm0.08$ & $1.78\pm0.49$ & $1.26\pm0.08$ & $1.63\pm0.11$ & $<0.87$ & $2.20\pm0.14$ & $2.68\pm0.64$ & $2.28\pm0.18$ \\
4 & $<1.49$ & $<2.20$ & $<1.98$ & $0.35\pm0.05$ & $<3.29$ & $0.49\pm0.06$ & $<0.28$ & $<0.54$ & $<0.34$ & $<0.37$ & $\cdots$ \\
5 & $<1.18$ & $<0.75$ & $<2.56$ & $0.52\pm0.06$ & $<3.94$ & $0.67\pm0.06$ & $0.70\pm0.08$ & $<0.69$ & $0.72\pm0.10$ & $<2.82$ & $0.65\pm0.13$ \\
6 & $<0.22$ & $<0.77$ & $<4.41$ & $0.32\pm0.05$ & $<2.43$ & $0.39\pm0.05$ & $0.28\pm0.07$ & $<0.48$ & $0.31\pm0.10$ & $<2.29$ & $0.55\pm0.14$ \\
7 & $1.42\pm0.34$ & $<6.24$ & $<12.94$ & $1.44\pm0.13$ & $2.92\pm0.63$ & $1.69\pm0.11$ & $1.35\pm0.14$ & $<0.75$ & $0.80\pm0.15$ & $2.00\pm0.56$ & $0.77\pm0.26$ \\
8 & $5.13\pm0.60$ & $5.66\pm0.94$ & $7.17\pm2.31$ & $3.79\pm0.29$ & $4.59\pm0.79$ & $3.72\pm0.19$ & $2.39\pm0.22$ & $1.74\pm0.20$ & $1.03\pm0.30$ & $<1.86$ & $<1.12$ \\
9 & $<1.24$ & $<1.92$ & $<1.27$ & $0.31\pm0.05$ & $<3.16$ & $0.56\pm0.06$ & $0.70\pm0.10$ & $<0.76$ & $1.02\pm0.12$ & $<5.25$ & $0.84\pm0.19$ \\
10 & $<-0.18$ & $<2.14$ & $<1.37$ & $0.25\pm0.04$ & $<2.70$ & $0.54\pm0.05$ & $0.46\pm0.07$ & $<0.36$ & $0.45\pm0.09$ & $<2.69$ & $<1.02$ \\
\end{longtable} 

\end{document}